\documentclass{ieeetmlcn}
\usepackage{amsmath,amssymb,amsfonts}

\usepackage{graphicx,color}
\usepackage{textcomp}
\usepackage{xcolor}
\usepackage{hyperref}
\usepackage{algorithm}
\usepackage[noend]{algpseudocode}
\usepackage{array}
\usepackage[caption=false,font=normalsize]{subfig}
\usepackage{textcomp}
\usepackage{stfloats}
\usepackage{url}
\usepackage{verbatim}
\usepackage{graphicx}
\usepackage{cite}
\usepackage{comment}
\usepackage{bm}
\usepackage{amsmath,amssymb,amsfonts}
\usepackage{comment}
\usepackage{optidef}
\usepackage[T1]{fontenc} 
\usepackage{cuted}
\usepackage{flushend}
\usepackage{bbm}
\usepackage{dsfont}
\usepackage{mathtools}
\usepackage{multirow}
\usepackage{float}
\usepackage{dirtytalk}
\usepackage{siunitx}
\usepackage{tcolorbox}
\usepackage{amsthm}

\makeatletter
\renewcommand{\p@subsection}{\thesection-}
\makeatother

\newtheorem{remark}{Remark}

\newtheorem{proposition}{Proposition}

\hypersetup{hidelinks}

\def\BibTeX{{\rm B\kern-.05em{\sc i\kern-.025em b}\kern-.08em
    T\kern-.1667em\lower.7ex\hbox{E}\kern-.125emX}}
\AtBeginDocument{\definecolor{tmlcncolor}{cmyk}{0.93,0.59,0.15,0.02}\definecolor{NavyBlue}{RGB}{0,86,125}}

\def\OJlogo{\vspace{-4pt}\includegraphics[height=18pt]{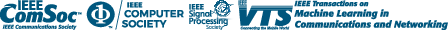}}
\def\seclogo{\vspace{10pt}\includegraphics[height=18pt]{new_logo}}

\begin{document}
\bstctlcite{IEEEexample:BSTcontrol}
\receiveddate{XX Month, XXXX}
\reviseddate{XX Month, XXXX}
\accepteddate{XX Month, XXXX}
\publisheddate{XX Month, XXXX}
\currentdate{XX Month, XXXX}
\doiinfo{TMLCN.2022.1234567}

\markboth{}{Author {et al.}}

\title{Optimizing Multiple BD-RISs Under Electromagnetic Interference and Inter-RIS Reflections: A Deep Unfolding Approach}

\author{Ishan Rangajith Koralege, Nhan Nguyen,~Senior~Member,~IEEE,\\
Prathapasinghe Dharmawansa,
and Nurul Huda Mahmood,~Member,~IEEE}
\affil{Centre for Wireless Communications, University of Oulu,
90014 Oulu, Finland}
\corresp{Corresponding author: Ishan Rangajith Koralege
(email: ishan.koralege@oulu.fi).}
\authornote{This work was supported by the Research Council of Finland funded projects ReWin-6G (Grant Number 357120), 6G-Concorse (Grant Number 359850) and 6G Flagship (Grant Number 369116).}

\begin{abstract}
Beyond-diagonal reconfigurable intelligent surfaces (BD-RISs) interconnect their elements through a tunable impedance network, which gives them more degrees of freedom than diagonal RISs. Since a passive surface reflects everything that reaches it, a BD-RIS in a dense deployment also re-radiates electromagnetic interference (EMI) from external sources and inter-RIS reflections (IRR) from neighboring surfaces. This paper studies the joint impact of EMI and IRR on a reciprocal multi-BD-RIS downlink system, which has largely been overlooked. The resulting non-convex weighted sum-rate maximization problem is made tractable by fractional programming and solved by alternating optimization. The precoders are updated in closed form, and the scattering matrix of each surface is updated by a Riemannian conjugate gradient method that uses a closed-form gradient capturing the EMI, the IRR, and the EMI propagated through the IRR path. To reduce the computational complexity, this iterative algorithm is unrolled into a fixed-depth network whose only trainable parameters are the per-layer step sizes, learned offline in place of run-time line search, while the algorithm remains interpretable. Moreover, since the controlling circuits of the inter-element connections draw power from the same budget as the transmission, we propose a two-step heuristic to prune the weak connections from the impedance network in BD-RIS under the joint impact of EMI and IRR. First, an $\ell_1$ penalty on the off-diagonal entries of the scattering matrix promotes sparse connectivity during optimization. Second, the weak connections are pruned from the circuit, and the freed power is reallocated for transmission. Simulations show that the deep unfolded solver converges faster than the conventional Riemannian solver, at a substantially lower computational cost. Moreover, pruning weak connections and reallocating the freed power recovers most of the rate loss caused by the circuit power consumption, particularly for large surfaces at low transmit power.
\end{abstract}


\maketitle

\section{INTRODUCTION}


Reconfigurable intelligent surfaces (RISs) are regarded as one of the key enabling technologies for sixth-generation (6G) wireless networks because of their ability to engineer the wireless propagation environment. An RIS consists of an array of nearly passive, tunable elements that dynamically reconfigure the incident electromagnetic waves. In the conventional architecture, each element is connected only to its own tunable impedance, so that the scattering matrix to be diagonal~\cite{koralege2025deepunfolding,karim2026passive}. Beyond-diagonal RIS (BD-RIS) adds tunable impedance between elements, so that a wave impinging on one element can be re-radiated by other elements, yielding a non-diagonal scattering matrix \cite{sena2025multiband}. For a reciprocal and lossless impedance network, the scattering matrix is symmetric and unitary \cite{fidanovski2026reciprocal}.

Since a passive surface reflects everything that reaches it, an RIS captures uncontrolled waves arriving from external sources and re-radiates them together with the desired signal, an effect known as electromagnetic interference (EMI)~\cite{torres2022emi}. When several surfaces are deployed close to each other, the signal reflected by one surface also reaches its neighboring surface, giving rise to inter-RIS reflection (IRR)~\cite{nguyen2023leveraging,liu2024noma}. In dense deployments, the two effects act together, and their coexistence degrades the performance more than either effect alone, an effect that most existing works overlook~\cite{koralege2026indoor}. This degradation cannot be neglected when designing the scattering matrices of the surfaces, and it is more pronounced for a BD-RIS, since its scattering matrix couples all elements~\cite{koralege2026bdris}. Although the elements of an RIS are nearly passive and consume little power themselves, the control circuits of its tunable impedance network still consume power~\cite{wang2024_RISpower}.  Besides the design of the scattering matrix and the precoders, the power consumed by the surface itself must be modeled, since each element and each inter-element connection draws circuit power. Existing models account for this circuit power per element, per amplifier, or per switch~\cite{bjornson2020irs,long2021active,nguyen2022hybrid,ntougias2026capacity}, and it can be a significant part of the total power consumption.

\subsection{Related Work}
A BD-RIS interconnects its elements through a tunable impedance network, which yields a non-diagonal scattering matrix that is symmetric and unitary for a reciprocal and lossless network~\cite{BdRisShenBruno,li2024ris20}. The works in~\cite{li2025tutorial,khan2026survey} offer a broader view of BD-RIS modeling, architectures, and design, and further references can be found therein. This work builds on three directions that have each received considerable attention for conventional RIS, and that hold significant potential for BD-RIS. The first direction is interference associated with RISs, namely the EMI captured from external sources~\cite{torres2022emi} and the IRR exchanged between neighboring surfaces~\cite{nguyen2023leveraging}. These effects have mostly been studied separately, and their joint impact has been addressed only recently, for diagonal RIS in~\cite{koralege2026indoor} and for BD-RIS in~\cite{koralege2026bdris}, where it is considered only when evaluating the design.

The second direction is learned iterative solvers, in particular deep unfolding~\cite{deepunfolding,deka2026}, which turns the iterations of an optimization algorithm into the layers of a network that learns only a few parameters, such as step sizes, and thereby reduces the computational complexity while preserving interpretability~\cite{liu2022deepunfolding,nguyen2024jcasunfolding}. The third direction is power consumption models, which account for the power drawn by the circuitry that tunes the surface~\cite{wang2024_RISpower,bjornson2020irs}, and which matter more for BD-RIS, where the number of tunable connections grows with the surface size.

\subsubsection{EMI, IRR, and Their Joint Effect}

A physically meaningful model for EMI in RIS-aided links was introduced in~\cite{torres2022emi}, which showed that EMI becomes more critical as the number of RIS elements grows. Subsequent works have used this model to quantify how EMI degrades specific metrics, such as the spectral efficiency of RIS-aided cell-free massive multiple-input multiple-output (MIMO) systems~\cite{qian2026star}, the secrecy rate under hardware impairments~\cite{banik2026secrecy}, the localization accuracy together with the achievable rate~\cite{hassouna2026emi}, and the outage probability and block error rate of multi-user ultra-reliable low-latency communication systems~\cite{chandra2022urllc}. Other works go beyond characterization and mitigate EMI through estimators or beamformers designed to counter it~\cite{long2024mmse}, and through pilot-efficient channel estimators that exploit the EMI statistics~\cite{demir2025shorterpilots}.

IRR arises when the signal reflected by one surface reaches another, and the literature treats it either as a resource or as interference. In the first view, the secondary reflection is a deliberate cooperative link between surfaces~\cite{han2020cooperative}. Along this line, \cite{nguyen2023leveraging} managed the IRR while exploiting the secondary reflections among multiple RISs, formulating weighted sum-rate (WSR) and minimum-rate maximization problems that are solved by alternating optimization (AO) over the coupled phase shifts of all surfaces. Later works exploit the same gain through common reflection patterns, inter-excitation-aware beamforming, and low-overhead channel estimation for double-RIS and double-BD-RIS architectures~\cite{zhang2024commonreflection,wang2025interexcitation,gao2026doublebdris}. In the second view, IRR is interference to be avoided or suppressed. Multi-hop path scheduling and beamforming avoid it by selecting which reflection paths carry the signal~\cite{ma2024multihop}, whereas joint equalizer, power, and phase-shift design cancels the inter-group interference~\cite{liu2024noma}.

The joint effect of EMI and IRR has received far less attention. To the best of our knowledge, for diagonal RIS it has been studied only in~\cite{koralege2026indoor}, which derived the asymptotic signal-to-interference-plus-noise ratio (SINR) under EMI, IRR, and both together, and optimized the phases against this interference-aware objective using the Riemannian conjugate gradient (RCG) method. It found that EMI dominates, except when the neighboring base station (BS) transmits at high power. For BD-RIS, the joint effect has been considered only at the evaluation stage in~\cite{koralege2026bdris}, where the scattering matrices were designed without knowledge of EMI and IRR. Designing the scattering matrices of BD-RIS with both effects taken into account therefore remains open.

\subsubsection{Learned Iterative Solvers}

Deep unfolding maps each iteration of an optimization algorithm to a layer of a neural network and learns only a small set of parameters, such as per-iteration step sizes, so it retains the interpretability of the original algorithm~\cite{deepunfolding}. Compared with black-box neural networks, it typically converges faster and requires far less training data and computation~\cite{deka2026}. Deep unfolding has been applied to a range of beamforming problems. For RIS-aided systems, \cite{liu2022deepunfolding} unfolded a stochastic successive convex approximation algorithm for joint active and passive beamforming, approaching the performance of the original algorithm at a much lower online complexity. 

In hybrid multiple-input multiple-output (MIMO) beamforming, \cite{nguyen2023thzunfolding} and \cite{zhu2026deepfp} unfolded projected gradient descent and fractional programming (FP), respectively. Similarly, \cite{nguyen2024jcasunfolding} unfolded a projected gradient ascent method for hybrid beamforming in joint communications and sensing, derived closed-form gradients for a dual communications-sensing objective, and learned only the step sizes, which preserves the interpretability and flexibility of the original optimizer. 

Deep unfolding has also been applied to RIS-assisted covert symbiotic radio, where \cite{he2024covert} unfolded gradient descent on the Lagrangian dual problem to jointly design the active and passive beamformers, and to near-field RIS systems, in which \cite{he2026nearfield} unfolded maximum-likelihood channel estimation and gradient-based hybrid beamforming, using a Riemannian gradient step on the unit-modulus manifold for the RIS coefficients during estimation. Both works consider a diagonal RIS and learn the step sizes together with additional offset parameters. To the best of our knowledge, deep unfolding has not yet been applied to BD-RIS.

\subsubsection{Power Consumption Modeling}

A passive surface still draws power, because the circuits that tune its elements must be supplied. Measurement-based models of this consumption were validated on several RIS prototypes in~\cite{wang2024_RISpower}. The authors in~\cite{bjornson2020irs} modeled this for a diagonal RIS by adding a term proportional to the number of elements to the total power of the RIS. The same per-element model underlay the energy-efficiency analysis of hybrid relay-reflecting surfaces in~\cite{nguyen2022hybrid}, which additionally included a fixed power per switch, and the active-RIS design in~\cite{long2021active}, where circuit and amplification power were drawn from a common budget. 

This power cost grows faster for a fully connected BD-RIS, whose impedance network requires a tunable connection between every pair of elements, in addition to each element's own connection. How the number of tunable connections affects the sum rate through a power budget shared with transmission remains, to the best of our knowledge, unaddressed in the BD-RIS literature.

\subsection{Motivations and Contributions}

RISs deliver on their promise when their scattering matrix is designed for the environment it actually operates in~\cite{koralege2026indoor}. Leaving EMI and IRR out of the design and considering them only when evaluating the result, as in~\cite{koralege2026bdris}, misdirects the extra degrees of freedom that motivate BD-RIS. This work accounts for both effects when designing the scattering matrices, so that these degrees of freedom are tuned to the environment the surface actually faces. For a reciprocal multi-BD-RIS network, considering EMI and IRR in scattering matrix designs of the different surfaces together in a single non-convex problem calls for an optimization method that alternates between the surfaces rather than a general-purpose toolbox used as in~\cite{koralege2026bdris}. Such a method should also converge quickly, adapt to the propagation environment it is deployed in, and remain interpretable instead of relying on a black-box mapping learned from large training data, all of which deep unfolding provides~\cite{deepunfolding}. Since a BD-RIS draws circuit power from every active inter-element connection in addition to its element circuits, this power cannot be neglected when the surface becomes large. Motivated by the above considerations, this paper studies the joint effect of EMI and IRR on the WSR maximization of a reciprocal multi-BD-RIS downlink system under a shared budget for transmit and circuit power, and makes the following contributions.

\begin{itemize}
\item To the best of our knowledge, this is the first work to account for the joint effect of EMI and IRR in the design of the scattering matrices of a reciprocal multi-BD-RIS network. It advances from the work~\cite{koralege2026bdris}, where the scattering matrices were optimized with the Manopt toolbox without considering EMI and IRR, which were introduced only at the evaluation stage. We formulate the resulting WSR maximization problem and make it tractable through FP, applying the Lagrangian dual transform (LDT) and the quadratic transform (QT). We derive the closed-form Euclidean gradient of the objective with respect to each scattering matrix, accounting for EMI, IRR, and their joint effect. Building on this gradient, we optimize the scattering matrices with an RCG method within an AO framework, where the precoders and the FP auxiliary variables are updated in closed form.

\item We unroll the Riemannian iteration into a fixed-depth solver called an unfolded Riemannian gradient ascent network (URGANet), in which the backtracking line search is replaced by per-layer step sizes learned offline. Since the step sizes are the only learned parameters, the solver performs exactly the operations of the iterative algorithm and remains fully interpretable, while its runtime is fixed and independent of the channel realization. The per-layer step sizes are trained end to end on the penalized objective, so each step size is chosen for its effect on the final iterate rather than greedily at each iteration as in the line search. As a result, URGANet reaches a higher WSR than the RCG solver with far fewer iterations and at a much lower computational cost.

\item In the presence of EMI and IRR, we introduce a two-step heuristic to reduce the power for the circuit controlling the impedance network, a power that is drawn from the same budget as the transmit power. To this end, we use an $\ell_1$ penalty on the off-diagonal entries of the scattering matrix during the optimization, which steers the solution toward sparse connectivity. After the optimization, the weak connections of the impedance network are pruned, keeping the design exactly lossless and reciprocal, and the power freed from the control circuit is reallocated to transmission. We show that this reallocation improves the WSR while also reducing the number of active connections, compared with the fully connected design.
\end{itemize}

The remainder of this paper is organized as follows. Section~\ref{sec:system} presents the system model, including the EMI, the IRR, and the power consumption model. Section~\ref{sec:problem} formulates the WSR maximization problem. Section~\ref{sec:rcg} develops the RCG solver based on FP and AO, together with its computational complexity. Section~\ref{sec:unfolding} unfolds this solver into the proposed URGANet and its training procedure. Section~\ref{sec:results} presents the numerical results, and Section~\ref{sec:conclusion} concludes the paper.


\section{System Model}
\label{sec:system}

\subsection{Network Topology and Assumptions}

\begin{figure}[t!]
    \centering
    \includegraphics[scale=0.285]{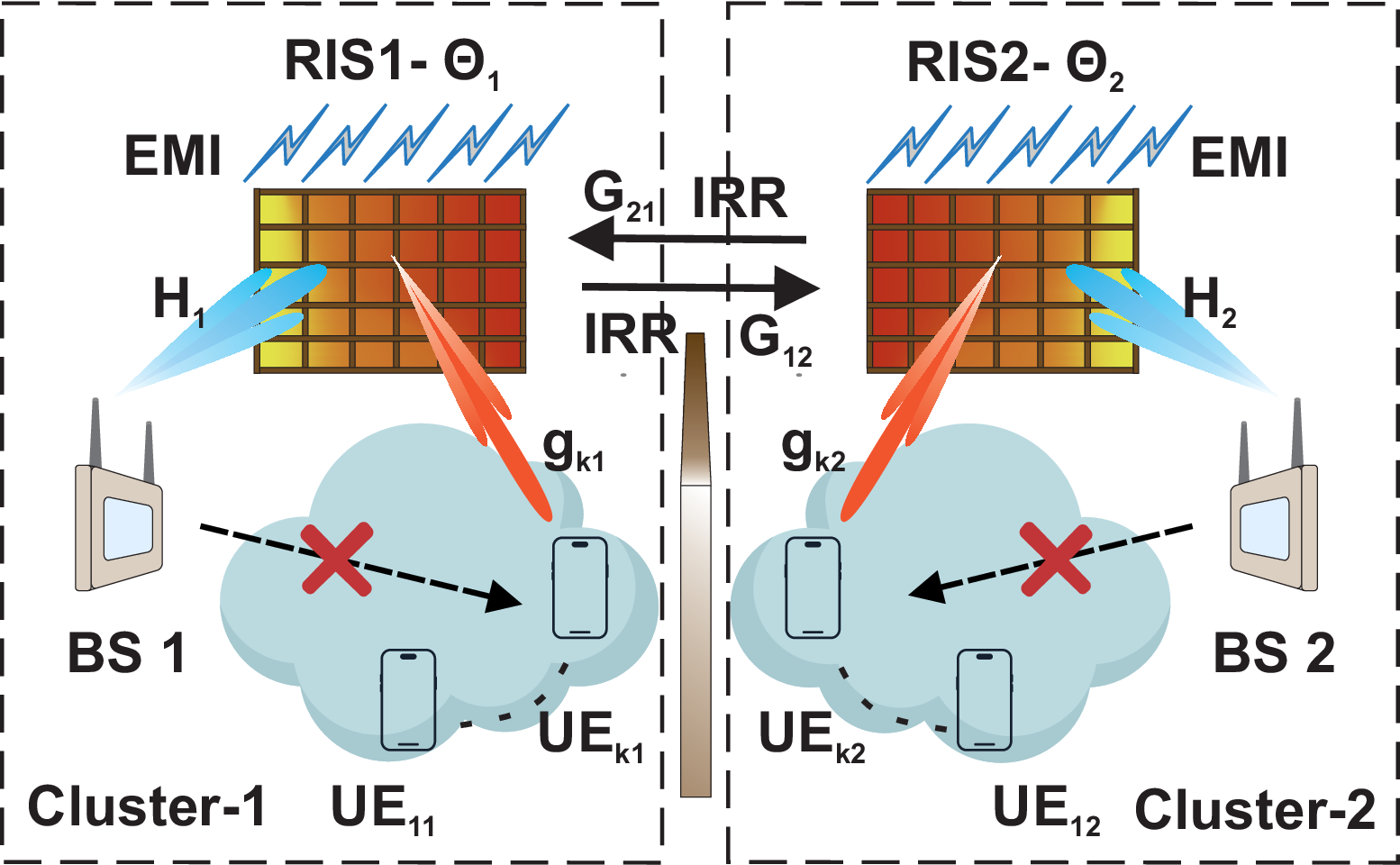}
    \caption{System model. An environment assisted by multiple BD-RISs.}
    \label{fig:system_model}
\end{figure}  

We consider a downlink multi-user multiple-input single-output (MU-MISO) system operating in a quasi-static environment, as illustrated in Fig.~\ref{fig:system_model}. Based on their spatial arrangement and communication requirements, the user equipments (UEs) are partitioned into two clusters indexed by $n \in \{1,2\}$. Each cluster is served by a base station (BS) equipped with $T_n$ antennas that communicates with $K_n$ single-antenna users. Direct interference between clusters is assumed negligible owing to inter-cluster blockage, and the direct BS-UE links are assumed weak or unavailable due to severe blockage in the propagation environment.

To ensure reliable coverage, an RIS comprising $L_n^2$ reflecting elements uniformly arranged in an $L_n \times L_n$ square grid is deployed within each cluster. The scattering matrix of the RIS in cluster $n$ is therefore $\bm{\Theta}_n \in \mathbb{C}^{L_n^2 \times L_n^2}$. This model permits both BD and conventional diagonal RIS architectures to be treated within a unified framework. The BS transmit vector in cluster $n$ is modeled as \begin{equation}
\mathbf{x}_n = \sum_{k=1}^{K_n} \mathbf{u}_{kn}\sqrt{p_{kn}}\,s_{kn},
\label{eq:tx_signal}
\end{equation}
where $\mathbf{u}_{kn} \in \mathbb{C}^{T_n \times 1}$ is the beamforming vector with $\|\mathbf{u}_{kn}\|_2 = 1$, $p_{kn}$ is the
transmit power allocated to the $k^{\text{th}}$ user, and $s_{kn} \in\mathbb{C}$ is the normalized data symbol with $\mathbb{E}[|s_{kn}|^2] = 1$.

\subsection{RIS Architectures and Scattering Matrix Constraints}
\label{subsec:arch}

Two RIS architectures are considered, distinguished by their
impedance-network topology.

\subsubsection{Fully Connected BD-RIS}
All RIS elements are interconnected through a reconfigurable impedance network, so that a signal incident on any one element may be redistributed and re-radiated by the entire surface. For a reciprocal and lossless network, the scattering matrix must be both symmetric and unitary \cite{li2024ris20, pozar2005microwave}, giving the feasible set
\begin{equation}
\mathcal{S}_n^{\mathrm{FC}} \triangleq
\big\{ \bm{\Theta}_n \in \mathbb{C}^{L_n^2 \times L_n^2} :
\bm{\Theta}_n = \bm{\Theta}_n^{\mathsf{T}},\
\bm{\Theta}_n \bm{\Theta}_n^{\mathsf{H}} = \mathbf{I}_{L_n^2} \big\}.
\label{eq:set_fc}
\end{equation}

\subsubsection{Single-Connected (Diagonal) RIS}
In the conventional architecture, each element is connected only to its own tunable impedance, with no electrical link to the others. The scattering matrix is then diagonal, so that symmetry holds by construction and losslessness reduces to a unit-modulus condition on each entry, which defines the feasible set
\begin{equation}
\mathcal{S}_n^{\mathrm{SC}} \triangleq
\big\{ \bm{\Theta}_n = \mathrm{diag}(\bm{\theta}_n) :
\bm{\theta}_n \in \mathbb{C}^{L_n^2},\
\big|[\bm{\theta}_n]_i\big| = 1,\ \forall i \big\}.
\label{eq:set_sc}
\end{equation}

Both architectures are treated within a single framework by writing $\bm{\Theta}_n \in \mathcal{S}_n$, where $\mathcal{S}_n = \mathcal{S}_n^{\mathrm{FC}}$ for a fully connected (FC) BD-RIS and $\mathcal{S}_n = \mathcal{S}_n^{\mathrm{SC}}$ for a single-connected (SC), i.e., diagonal, RIS.

\subsection{Channel and Spatial Correlation Model}

For the $n^{\text{th}}$ RIS, each reflecting element occupies an area $A_n$, and the elements form a uniform $L_n \times L_n$ grid with spacing $\sqrt{A_n}$ in the $xy$-plane \cite{koralege2026indoor}. We denote by $\mathbf{d}_l^{(n)} \in \mathbb{R}^3$ the position of the $l^{\text{th}}$ element. A distance-dependent pathloss model is adopted for all links $a \in\{\text{BS-RIS},
\text{RIS-UE}\}$ of the $n^{\text{th}}$ cluster\cite{koralege2026bdris},
\begin{equation}
\beta_a^{(n)}(d_{\mathrm{3D}}) = d_{\mathrm{3D}}^{-\alpha_n},
\end{equation}
where $d_{\mathrm{3D}}$ denotes the three-dimensional distance in meters and $\alpha_n$ the pathloss exponent.

The channel between the BS and the RIS of cluster $n$ is denoted $\mathbf{H}_n \in \mathbb{C}^{L_n^2 \times T_n}$, and the channel vector between the RIS and the $k^{\text{th}}$ user is $\mathbf{g}_{kn} = [g_{kn,1},\dots,g_{kn,L_n^2}]^\mathsf{T}\in
\mathbb{C}^{L_n^2 \times 1}$, with $k \in \{1,\dots,K_n\}$. All channel coefficients are spatially correlated, so that $\mathrm{vec}(\mathbf{H}_n) \sim \mathcal{CN}\!\left(\mathbf{0},\, A_n \beta_{\text{BS-RIS}}^{(n)} \mathbf{I}_{T_n} \otimes \mathbf{R}_n\right)$ and $\mathbf{g}_{kn} \sim \mathcal{CN}\!\left(\mathbf{0},\, A_n \beta_{\text{RIS-UE}}^{(n)} \mathbf{R}_n\right)$, where $\mathbf{R}_n$ is the spatial correlation matrix of the $n^{\text{th}}$ RIS, with \cite{torres2022emi}
\begin{equation}
[\mathbf{R}_n]_{l,\tilde{l}} = \mathrm{sinc}\!\left(\frac{2\|\mathbf{d}_l^{(n)} - \mathbf{d}_{\tilde{l}}^{(n)}\|}{\lambda_c}\right).
\label{eq:R}
\end{equation}
Here, $\lambda_c$ is the carrier wavelength.

\subsection{Interference Models}

External electromagnetic sources impinging on the RIS of cluster $n$ are modeled as
\begin{equation}
\mathbf{n}_n \sim \mathcal{CN}(\mathbf{0},\, A_n \sigma_n^2 \mathbf{R}_n),
\qquad \mathbb{E}\{\mathbf{n}_n\mathbf{n}_n^{\mathsf{H}}\} = A_n \sigma_n^2 \mathbf{R}_n,
\end{equation}
where $\sigma_n^2$ denotes the EMI power density. Because the RIS passively re-radiates all incident signals, the EMI is reflected towards the users together with the desired signal, and is therefore shaped by $\bm{\Theta}_n$. The IRR channel $\mathbf{G}_{nm}$ from the $n^{\text{th}}$ RIS to the $m^{\text{th}}$ RIS is modeled as
\begin{equation}
\mathrm{vec}(\mathbf{G}_{nm}) \sim \mathcal{CN}\!\left(\mathbf{0},\, \sqrt{A_n A_m}\,\beta_{nm}\mathbf{I}_{L_1^2 L_2^2}\right),
\end{equation}
where $\beta_{nm}$ captures the pathloss between the two surfaces. An identity covariance is assumed for simplicity.

\subsection{Received Signal and SINR}

Under the joint effect of EMI and IRR, the signal received by the $k^{\text{th}}$ user in cluster $n$ is
\begin{multline}
y_{kn} = \underbrace{\mathbf{g}_{kn}^{\mathsf{H}} \bm{\Theta}_n (\mathbf{H}_n \mathbf{x}_n + \mathbf{n}_n)}_{\text{Reflection via the } n^{\text{th}} \text{ RIS}} \\
+ \underbrace{\mathbf{g}_{kn}^{\mathsf{H}} \bm{\Theta}_n \mathbf{G}_{mn}^{\mathsf{H}} \bm{\Theta}_m (\mathbf{H}_m \mathbf{x}_m + \mathbf{n}_m)}_{\text{IRR from the } m^{\text{th}} \text{ RIS to the } n^{\text{th}} \text{ RIS}} + n_w,
\end{multline}
where $m \neq n$ and $n_w \sim \mathcal{CN}(0,\sigma_w^2)$ is the additive white Gaussian noise. It is convenient to define the direct and IRR-borne effective channels
\begin{align}
\mathbf{e}_{kn}^{\mathsf{H}} &= \mathbf{g}_{kn}^{\mathsf{H}} \bm{\Theta}_n \mathbf{H}_n \in \mathbb{C}^{1\times T_n},\\
\mathbf{f}_{kn}^{\mathsf{H}} &= \mathbf{g}_{kn}^{\mathsf{H}} \bm{\Theta}_n \mathbf{G}_{mn}^{\mathsf{H}} \bm{\Theta}_m \mathbf{H}_m \in \mathbb{C}^{1\times T_m}.
\end{align}
Consequently, the resulting SINR is given in \eqref{eq:sinr} at the top of the page, where the four interference contributions are, in order, the intra-cluster multi-user interference, the IRR-borne signal leakage from the neighbouring cluster, the local EMI reflected by RIS $n$, and the EMI incident on RIS $m$ that reaches the user through the inter-RIS path.

\begin{figure*}[t]
\begin{equation}
\gamma_{kn} =
\frac{p_{kn}\,|\mathbf{e}_{kn}^{\mathsf{H}} \mathbf{u}_{kn}|^2}
{\displaystyle\sum_{i \neq k} p_{in} |\mathbf{e}_{kn}^{\mathsf{H}} \mathbf{u}_{in}|^2
+ \sum_{j=1}^{K_m} p_{jm} |\mathbf{f}_{kn}^{\mathsf{H}} \mathbf{u}_{jm}|^2
+ A_n \sigma_n^2\, \mathbf{g}_{kn}^{\mathsf{H}} \bm{\Theta}_n \mathbf{R}_n \bm{\Theta}_n^{\mathsf{H}} \mathbf{g}_{kn}
+ A_m \sigma_m^2\, \mathbf{g}_{kn}^{\mathsf{H}} \bm{\Theta}_n \mathbf{G}_{mn}^{\mathsf{H}} \bm{\Theta}_m \mathbf{R}_m \bm{\Theta}_m^{\mathsf{H}} \mathbf{G}_{mn} \bm{\Theta}_n^{\mathsf{H}} \mathbf{g}_{kn}
+ \sigma_w^2}
\label{eq:sinr}
\end{equation}
\hrulefill
\end{figure*}

\subsection{Hardware Power Model}\label{subsec:power}
The additional degrees of freedom of the fully connected BD-RIS are provided by a reconfigurable impedance network with impedance matrix $\mathbf{Z}_{\mathrm{I},n}$, which is related to the scattering matrix by \cite[Eq.~(9)]{BdRisShenBruno}
\begin{equation}
\bm{\Theta}_n = \big(\mathbf{Z}_{\mathrm{I},n} + Z_0\mathbf{I}\big)^{-1}
               \big(\mathbf{Z}_{\mathrm{I},n} - Z_0\mathbf{I}\big),
\label{eq:theta_Z}
\end{equation}
where $Z_0 \in \mathbb{R}$ is the reference impedance. Conversely, the network that realizes a given scattering matrix is obtained as
\begin{equation}
\mathbf{Z}_{\mathrm{I},n}^{-1} = Z_0^{-1}\big(\mathbf{I} + \bm{\Theta}_n\big)^{-1}
                                \big(\mathbf{I} - \bm{\Theta}_n\big),
\label{eq:Zinv}
\end{equation}
assuming that $\mathbf{I} + \bm{\Theta}_n$ is invertible. The scattering matrices designed in this work are symmetric and unitary, i.e., $\bm{\Theta}_n \in \mathcal{S}_n$. This is equivalent to a lossless and reciprocal network, i.e., $\mathbf{Z}_{\mathrm{I},n} = \sqrt{-1}\,\mathbf{X}_{\mathrm{I},n}$ with a real symmetric reactance matrix $\mathbf{X}_{\mathrm{I},n}$ \cite[Eqs.~(15), (16)]{BdRisShenBruno}. Hence, the network obtained from \eqref{eq:Zinv} is purely reactive by construction, and
\begin{equation}
Z_0\,\mathbf{Z}_{\mathrm{I},n}^{-1} = \sqrt{-1}\,\mathbf{B}_n,
\label{eq:B}
\end{equation}
where $\mathbf{B}_n$ is the real and symmetric normalized susceptance matrix.

The tunable impedance $Z_{i,j} = \sqrt{-1}\,X_{i,j}$ connecting elements $i$ and $j$ enters through the inverse, $[\mathbf{Z}_{\mathrm{I},n}^{-1}]_{ij} = -1/Z_{i,j} = \sqrt{-1}\,/X_{i,j}$, $i \neq j$ \cite[Eq.~(13)]{BdRisShenBruno}, so that $[\mathbf{B}_n]_{ij} = Z_0/X_{i,j}$ and a removed (open) connection corresponds to $[\mathbf{B}_n]_{ij} = 0$. Because of the matrix inverses in \eqref{eq:theta_Z} and \eqref{eq:Zinv}, the zero pattern of $\bm{\Theta}_n$ does not reveal the connections. A zero entry of $\bm{\Theta}_n$ does not imply that two elements are disconnected, and a removed connection does not imply $[\bm{\Theta}_n]_{ij} = 0$. By reciprocity, the number of independently tunable inter-element connections is
\begin{equation}
c_n^{\mathrm{full}} = \frac{L_n^2(L_n^2 - 1)}{2}, \label{eq:cfull}
\end{equation}
corresponding to the strictly upper triangular entries of $\mathbf{B}_n$. In addition, each element is connected to its own tunable impedance, giving $L_n^2$ further circuits \cite{BdRisShenBruno}. These connections are present in every architecture considered, including the diagonal RIS, and are never removed. Only the inter-element connections distinguish the architectures and are subject to pruning.

Each tunable impedance, i.e., each of the $L_n^2$ terminations and each inter-element connection, is realized by a physical tuning circuit that draws a control power $P_e$ irrespective of the impedance value it presents. Since $\mathbf{B}_n$ is determined by $\bm{\Theta}_n$ through \eqref{eq:Zinv}, the number of active inter-element connections is a function of the scattering matrix,
\begin{equation}
c_n(\bm{\Theta}_n) = \tfrac{1}{2}\big\|\mathrm{offdiag}(\mathbf{B}_n)\big\|_0,
\label{eq:cn}
\end{equation}
where $\|\cdot\|_0$ counts the nonzero entries and the factor $\tfrac{1}{2}$ accounts for the symmetry of $\mathbf{B}_n$. Thus $c_n = c_n^{\mathrm{full}}$ for a fully connected surface and $c_n = 0$ when every inter-element connection is removed, recovering the diagonal architecture. Since a numerically optimized network has no exact zeros, the weak connections are removed after optimization by setting $[\mathbf{B}_n]_{ij} = 0$ whenever $|[\mathbf{B}_n]_{ij}| < B_{\mathrm{th}}$, i.e., whenever the connecting reactance exceeds $X_{\max} = Z_0/B_{\mathrm{th}}$. The diagonal entries are retained (the ground reactances are re-tuned accordingly), and the scattering matrix is recomputed from \eqref{eq:theta_Z}, which in terms of the pruned matrix reads
\begin{equation}
\bm{\Theta}_n = \big(\mathbf{I} + \sqrt{-1}\,\mathbf{B}_n\big)^{-1}
               \big(\mathbf{I} - \sqrt{-1}\,\mathbf{B}_n\big).
\label{eq:theta_pruned}
\end{equation}
Since the pruned $\mathbf{B}_n$ remains real and symmetric, the recomputed $\bm{\Theta}_n$ is exactly unitary and symmetric, the pruned design remains feasible, and its connection count \eqref{eq:cn} equals the number of retained connections.

We further assume that the control circuit power of the RIS and the transmit power of the BS share a total power budget $P_n$ at the $n^{\text{th}}$ cluster. This is a system-level constraint on the total consumption of the cluster rather than a statement about the supply circuitry, and it ensures that architectures with different circuit consumption are compared at the same total power, giving
\begin{equation}
\sum_{k=1}^{K_n} p_{kn} + \big(L_n^2 + c_n\big) P_e \le P_n, \qquad p_{kn} \ge 0.
\label{eq:power}
\end{equation}
Constraint \eqref{eq:power} captures the trade-off between the control offered by the impedance network and the power left for transmission. A fully connected surface offers the greatest control over the propagation environment but reserves $\big(L_n^2 + c_n^{\mathrm{full}}\big) P_e$ of the budget before any signal is transmitted, against $L_n^2 P_e$ for the diagonal surface.

\section{Problem Formulation}
\label{sec:problem}

In this section, we formulate the interference-aware WSR maximization problem and then reformulate it with penalty terms that promote reciprocity and sparse connectivity, while unitarity is enforced on the manifold.

\subsection{Interference-Aware WSR}

The achievable rate of the $k^{\text{th}}$ user in cluster $n$ can be approximated by the Shannon rate
$\log_2(1+\gamma_{kn})$, with $\gamma_{kn}$ given by \eqref{eq:sinr}. Our objective is the WSR over both clusters,
\begin{equation}
R(\bm{\Theta}_1, \bm{\Theta}_2)
= \sum_{n=1}^{2} \sum_{k=1}^{K_n}
  w_{kn}\log_2\!\left(1+\gamma_{kn}\right),
\label{eq:wsr}
\end{equation}
where each user $k$ in cluster $n$ is assigned a weight $w_{kn} \ge 0$. The WSR in \eqref{eq:wsr} accounts for the individual and joint effects of EMI and IRR. Consequently, the scattering matrices are optimized with full knowledge of the interference they will ultimately face. The scattering matrices $\bm{\Theta}_1$ and $\bm{\Theta}_2$ are the only quantities optimized in this work. The beamformers are obtained from $\bm{\Theta}_n$ by the closed-form precoder below, and the transmit powers by the allocation \eqref{eq:power_alloc} of Section~\ref{subsec:problem}, which is what allows \eqref{eq:wsr} to be written as a function of $(\bm{\Theta}_1,\bm{\Theta}_2)$ alone. To be specific, we employ a minimum mean square error (MMSE) precoder, computed from the effective channel $\mathbf{E}_n = [\mathbf{e}_{1n},\dots,\mathbf{e}_{K_n n}]^{\mathsf{H}} \in \mathbb{C}^{K_n \times T_n}$ as
\begin{equation}
\tilde{\mathbf{U}}_n = \mathbf{E}_n^{\mathsf{H}}\big(\mathbf{E}_n\mathbf{E}_n^{\mathsf{H}} + \varrho_n \mathbf{I}_{K_n}\big)^{-1},
\qquad
\varrho_n = \frac{K_n \sigma_w^2}{\sum_{k=1}^{K_n} p_{kn}},
\label{eq:mmse}
\end{equation}
where $\varrho_n$ is the standard regularization for a total transmit power $\sum_k p_{kn}$. The unit-norm beamformers are obtained by normalizing the columns of $\tilde{\mathbf{U}}_n = [\tilde{\mathbf{u}}_{1n},\dots,\tilde{\mathbf{u}}_{K_n n}]$, i.e., $\mathbf{u}_{kn} = \tilde{\mathbf{u}}_{kn}/\|\tilde{\mathbf{u}}_{kn}\|_2$, while the powers $p_{kn}$ are set independently by the equal power allocation. Since \eqref{eq:mmse} depends only on $\mathbf{E}_n$ and $\sigma_w^2$, the precoder accounts for neither the EMI terms nor the IRR leakage towards the users of the other cluster. 

\subsection{Optimization Problem}
\label{subsec:problem}

The design is subject to the constraints established in Section~\ref{sec:system}. Each scattering matrix must lie in the feasible set $\mathcal{S}_n$ of its architecture. Incorporating these constraints with \eqref{eq:wsr}, the optimization problem becomes
\begin{subequations}
\label{eq:P1}
\begin{align}
\max_{\bm{\Theta}_1,\,\bm{\Theta}_2}\quad
& R(\bm{\Theta}_1,\bm{\Theta}_2)
\label{eq:P1a}\\
\textrm{s.t.}\quad
& \bm{\Theta}_n \in \mathcal{S}_n, \qquad n = 1,2.
\label{eq:P1b}
\end{align}
\end{subequations}
Here, the transmit power $p_{kn}$ of each user is given by equal power allocation,
\begin{equation}
p_{kn} = \frac{P_n - \big(L_n^2 + c_n\big)P_e}{K_n},
\qquad k = 1,\dots,K_n.
\label{eq:power_alloc}
\end{equation}
This choice isolates the impact of the RIS architecture and of EMI and IRR on the WSR because all architectures share the same budget and allocation rule. Setting $\mathcal{S}_n = \mathcal{S}_n^{\mathrm{FC}}$ gives the BD-RIS design, while $\mathcal{S}_n = \mathcal{S}_n^{\mathrm{SC}}$ gives the diagonal RIS design, for which $c_n = 0$ since $\mathbf{Z}_{\mathrm{I},n}^{-1}$ is diagonal, the circuit power reduces to that of the $L_n^2$ terminations, and $p_{kn} = (P_n - L_n^2P_e)/K_n$. The connection count $c_n$ in \eqref{eq:power_alloc} is determined by $\bm{\Theta}_n$, since $\bm{\Theta}_n$ is related to $\mathbf{B}_n$ through \eqref{eq:Zinv}. The transmit powers therefore also depend on $\bm{\Theta}_n$, which makes \eqref{eq:P1} difficult to solve directly. We therefore adopt a two-step heuristic. In the first step, \eqref{eq:P1} is solved with the powers fixed at $c_n = c_n^{\mathrm{full}}$. For the fully connected network, sparse connectivity is promoted by the penalty introduced in Section~\ref{subsec:penalized}. In the second step, the weak connections of the resulting network are pruned as described in Section~\ref{subsec:power}, and the powers are recomputed by \eqref{eq:power_alloc} with the pruned $c_n$.

Enforcing unitarity and symmetry at the same time requires working on the intersection of the two sets, which is difficult to handle directly~\cite{fidanovski2026reciprocal}. In addition, we aim to reduce the number of connections in the control circuit of the impedance network, which lowers its power consumption and allows the saved power to be redistributed to transmission. We address both through workaround modifications of the objective function, as follows.

\subsection{Penalized Objective}
\label{subsec:penalized}

\emph{Reciprocity penalty.} Optimizing over the intersection of the unitary and symmetric sets requires a dedicated manifold treatment~\cite{fidanovski2026reciprocal}.  We work around this by keeping the unitary constraint as the exact manifold on which the iterates evolve, and relaxing the symmetry requirement during optimization into the penalty
\begin{equation}
\Psi(\bm{\Theta}_n)
= \left\|\bm{\Theta}_n - \bm{\Theta}_n^{\mathsf{T}}\right\|_F^2,
\label{eq:psi}
\end{equation}
which vanishes exactly on the set of symmetric matrices and otherwise grows with the degree of asymmetry. This penalty only promotes symmetry rather than guaranteeing it, so reciprocity is restored by projecting the terminal iterate onto the symmetric unitary set once the algorithm converges.

\emph{Sparsity penalty.} Since $c_n$ does not enter the first step, sparse connectivity is promoted by the $\ell_1$ penalty
\begin{equation}
  \Omega(\bm{\Theta}_n) = \sum_{i \neq j} \big|[\bm{\Theta}_n]_{ij}\big|,
  \label{eq:sparsity}
\end{equation}
which steers the solution toward sparse connectivity between the elements of the surface. The penalty is motivated by the limiting case in which all off-diagonal entries of $\bm{\Theta}_n$ vanish. $\mathbf{B}_n$ and $\bm{\Theta}_n$ are related through a matrix inverse, so a small $|[\bm{\Theta}_n]_{ij}|$ does not imply a small $|[\mathbf{B}_n]_{ij}|$, and $\Omega$ does not count the connections.

\emph{Relaxed problem.} Incorporating \eqref{eq:wsr}, \eqref{eq:psi} and \eqref{eq:sparsity}, the penalized objective is
\begin{equation}
F(\bm{\Theta}_1,\bm{\Theta}_2)
= R(\bm{\Theta}_1,\bm{\Theta}_2)
- \nu \sum_{n=1}^{2} \Psi(\bm{\Theta}_n)
- \lambda \sum_{n=1}^{2} \Omega(\bm{\Theta}_n),
\label{eq:F}
\end{equation}
where $\nu \ge 0$ and $\lambda \ge 0$ are the reciprocity and sparsity weights respectively, and the problem solved in Sections~\ref{sec:rcg} and \ref{sec:unfolding} is
\begin{subequations}
\label{eq:P2}
\begin{align}
\quad
\max_{\bm{\Theta}_1,\,\bm{\Theta}_2}\quad
& F(\bm{\Theta}_1,\bm{\Theta}_2)
\label{eq:P2a}\\
\textrm{s.t.}\quad
& \bm{\Theta}_n \in \mathcal{M}_n, \qquad n = 1,2,
\label{eq:P2b}
\end{align}
\end{subequations}
where $\mathcal{M}_n$ is the manifold on which losslessness is enforced, namely the unitary manifold
\begin{equation}
\mathcal{U}(L_n^2, L_n^2;\mathbb{C})
= \big\{\bm{\Theta}_n \in \mathbb{C}^{L_n^2\times L_n^2} :
\bm{\Theta}_n\bm{\Theta}_n^{\mathsf{H}} = \mathbf{I}_{L_n^2}\big\}
\label{eq:stiefel}
\end{equation}
for the fully connected architecture, and the complex circle manifold
\begin{equation}
\mathcal{C}_1^{L_n^2}
= \big\{\mathbf{z} \in \mathbb{C}^{L_n^2} : |z_i| = 1,\
i = 1,\dots,L_n^2\big\}
\label{eq:circle}
\end{equation}
for the diagonal one, on which $\bm{\Theta}_n = \mathrm{diag}(\mathbf{z})$. Iterates remain on $\mathcal{M}_n$ by construction, up to numerical precision, so losslessness never needs to be restored. Throughout \eqref{eq:P2}, the powers are fixed by \eqref{eq:power_alloc} at $c_n = c_n^{\mathrm{full}}$, as in the first step of Section~\ref{subsec:problem}, so \eqref{eq:P2} contains no power constraint.

\begin{remark}
\label{rem:unified} Problem \eqref{eq:P2} covers both architectures. On $\mathcal{S}_n^{\mathrm{SC}}$, every iterate is diagonal, hence symmetric with no off-diagonal entries. So $\Psi(\bm{\Theta}_n) = \Omega(\bm{\Theta}_n) = 0$ identically and $F$ reduces to $R$ irrespective of $\nu$ and $\lambda$. In implementation, one can simply set $\nu = \lambda = 0$. The diagonal RIS design is therefore recovered from \eqref{eq:P2} by deactivating both penalties and replacing the unitary manifold and its QR decomposition-based retraction with the complex circle manifold, with the objective, the FP transforms, and the AO over the two surfaces.
\end{remark}

\section{RCG Solution}
\label{sec:rcg}

Problem~\eqref{eq:P2} is difficult to solve directly. For fixed $\bm{\Theta}_m$, the objective is a weighted sum of logarithms of ratios whose numerators and denominators are both quadratic in $\bm{\Theta}_n$, and it is therefore non-convex. We make it tractable through the FP reformulation of the objective. This section then develops a model-based solver for problem~\eqref{eq:P2}, which applies RCG on the manifold $\mathcal{M}_n$ defined by~\eqref{eq:P2b} and covers both architectures, as described in Remark~\ref{rem:unified}. RCG requires the Euclidean gradient, which we derive in closed form. The IRR terms additionally contain the product $\bm{\Theta}_n\mathbf{G}_{mn}^{\mathsf{H}}\bm{\Theta}_m$, and the two surfaces therefore cannot be designed independently. We address this with AO, updating $\bm{\Theta}_1$ and $\bm{\Theta}_2$ in turn, and we give the complete algorithm at the end of the section. Besides serving as a performance benchmark, the closed-form gradient is also used in every layer of URGANet in Section~\ref{sec:unfolding}.

\subsection{FP Reformulation}
\label{subsec:fp}

The obstacle to direct optimization of \eqref{eq:P2} is that each rate is the logarithm of a ratio of quadratic forms in the scattering matrices. Following \cite{ShenFP1,ShenFP2}, we remove it in two steps, applied to each user. For compactness, let us write the SINR \eqref{eq:sinr} as
$\gamma_{kn} = S_{kn}/I_{kn}$, where
$S_{kn} = p_{kn}|\mathbf{e}_{kn}^{\mathsf H}\mathbf{u}_{kn}|^2$ is the
desired signal power and $I_{kn}$ is the denominator of
\eqref{eq:sinr}. For surface $n$, let $m \neq n$ be the index of the other surface,
and define the vectors
$\tilde{\mathbf{c}}_{jm} = \mathbf{G}_{mn}^{\mathsf H}\bm{\Theta}_m
\mathbf{H}_m\mathbf{u}_{jm}$ and the matrix
$\tilde{\mathbf{R}}_{mn} = \mathbf{G}_{mn}^{\mathsf H}\bm{\Theta}_m
\big(A_m\sigma_m^2\mathbf{R}_m\big)\bm{\Theta}_m^{\mathsf H}\mathbf{G}_{mn}$,
which collect the IRR signal and the IRR-borne EMI arriving through
RIS~$m$. Since $\mathbf{f}_{kn}^\mathsf{H}\mathbf{u}_{jm} = \mathbf{g}_{kn}^\mathsf{H}\bm{\Theta}_n\tilde{\mathbf{c}}_{jm}$, the sum $D_{kn} = S_{kn} + I_{kn}$ can be written as
\begin{equation}
\begin{split}
D_{kn} &= \sum_{i=1}^{K_n} p_{in}\,|\mathbf{e}_{kn}^{\mathsf H}\mathbf{u}_{in}|^2
+ \sum_{j=1}^{K_m} p_{jm}\,
\big|\mathbf{g}_{kn}^{\mathsf H}\bm{\Theta}_n\tilde{\mathbf{c}}_{jm}\big|^2\\
&\quad + A_n\sigma_n^2\,\mathbf{g}_{kn}^{\mathsf H}\bm{\Theta}_n\mathbf{R}_n
\bm{\Theta}_n^{\mathsf H}\mathbf{g}_{kn}
+ \mathbf{g}_{kn}^{\mathsf H}\bm{\Theta}_n\tilde{\mathbf{R}}_{mn}
\bm{\Theta}_n^{\mathsf H}\mathbf{g}_{kn} \\
&\quad+ \sigma_w^2,
\end{split}
\label{eq:D}
\end{equation}
in which every term is an explicit function of $\bm{\Theta}_n$, since
$\mathbf{e}_{kn}^{\mathsf H} = \mathbf{g}_{kn}^{\mathsf H}\bm{\Theta}_n\mathbf{H}_n$.

The LDT \cite{ShenFP2} replaces the rate
$\log_2(1+\gamma_{kn})$ by
\begin{equation}
\bar{\eta}_{kn}(\bm{\Theta}_1,\bm{\Theta}_2,\tau_{kn})
= \log_2(1+\tau_{kn}) - \frac{\tau_{kn}}{\ln 2}
+ \frac{1+\tau_{kn}}{\ln 2}\cdot\frac{S_{kn}}{D_{kn}},
\label{eq:ldt}
\end{equation}
where $\tau_{kn}$ denotes the real auxiliary variable introduced by the LDT, whose optimal value coincides with the SINR,
\begin{equation}
\tau_{kn}^{\star} = \gamma_{kn} = \frac{S_{kn}}{I_{kn}}.
\label{eq:tau}
\end{equation}
The ratio $S_{kn}/D_{kn}$ is still not concave in $\bm{\Theta}_n$, so we apply the QT \cite{ShenFP1}, introducing the complex auxiliary variable $\zeta_{kn}$ to obtain the reformulation
\begin{multline}
\hat{\eta}_{kn}(\bm{\Theta}_1,\bm{\Theta}_2,\tau_{kn},\zeta_{kn})
= \log_2(1+\tau_{kn}) - \frac{\tau_{kn}}{\ln 2} \\
+ \frac{1+\tau_{kn}}{\ln 2}
\Big[ 2\sqrt{p_{kn}}\,
\Re\{\zeta_{kn}^{*}\mathbf{e}_{kn}^{\mathsf{H}}\mathbf{u}_{kn}\}
- |\zeta_{kn}|^2 D_{kn} \Big],
\label{eq:qt}
\end{multline}
where $\zeta_{kn}$ is
\begin{equation}
\zeta_{kn}^{\star}
= \frac{\sqrt{p_{kn}}\,\mathbf{e}_{kn}^{\mathsf{H}}\mathbf{u}_{kn}}
       {D_{kn}},
\label{eq:y}
\end{equation}
where $\Re\{\cdot\}$ denotes the real part of a complex number. Because the QT is applied to $S_{kn}/D_{kn}$ with $(1+\tau_{kn})$ kept as an outer weight, $\zeta_{kn}^{\star}$ does not depend on $\tau_{kn}$, and the two auxiliary variables can be updated in closed form independently of each other.

Combining \eqref{eq:qt} with the penalties of Section~\ref{subsec:penalized}, the objective becomes
\begin{multline}
\hat{F}(\bm{\Theta}_1,\bm{\Theta}_2,\bm{\tau},\mathbf{\zeta})
= \sum_{n=1}^{2}\sum_{k=1}^{K_n} w_{kn}\,\hat{\eta}_{kn} \\
- \nu\sum_{n=1}^{2}\Psi(\bm{\Theta}_n)
- \lambda\sum_{n=1}^{2}\Omega(\bm{\Theta}_n),
\label{eq:surrogate}
\end{multline}
and problem \eqref{eq:P2} is equivalently written as
\begin{subequations}
\label{eq:P3}
\begin{align}
\quad
\max_{\bm{\Theta}_1,\,\bm{\Theta}_2,\,\bm{\tau},\,\bm{\zeta}}\quad
& \hat{F}(\bm{\Theta}_1,\bm{\Theta}_2,\bm{\tau},\bm{\zeta})
\label{eq:P3a}\\
\textrm{s.t.}\quad
& \bm{\Theta}_n \in \mathcal{M}_n, \qquad n = 1,2,
\label{eq:P3b}\\
& \tau_{kn} \ge 0,\ \zeta_{kn} \in \mathbb{C}, \qquad \forall k,n,
\label{eq:P3c}
\end{align}
\end{subequations}
where $\bm{\tau} = \{\tau_{kn}\}$ and $\bm{\zeta} = \{\zeta_{kn}\}$ collect the auxiliary variables introduced by the LDT and the QT, respectively. The FP reformulation belongs to the first step of Section~\ref{subsec:problem}. Since the powers are fixed by \eqref{eq:power_alloc} with $c_n = c_n^{\mathrm{full}}$ during this step, \eqref{eq:P3} does not need the power constraint \eqref{eq:power}. The pruning and the recomputation of the powers by \eqref{eq:power_alloc} with the pruned connection count form the second step, and are applied to the output of the solver.

\subsection{Closed-Form Euclidean Gradient}
\label{subsec:gradient}

We now give the Euclidean gradient of the reformulated objective
\eqref{eq:surrogate} with respect to $\bm{\Theta}_n$, with
$\bm{\Theta}_m$, the precoders and the auxiliaries
$(\bm{\tau},\bm{\zeta})$ held fixed. Since $\hat{F}$ is real-valued and $\bm{\Theta}_n$ is complex, we follow
\cite{hjorungnes2011complex, fidanovski2026reciprocal} and use the complex gradient
\begin{equation}
\nabla_{\bm{\Theta}_n} f \triangleq
2\,\frac{\partial f}{\partial \bm{\Theta}_n^{*}},
\label{eq:cgrad}
\end{equation}
which points in the direction of steepest ascent. To state the result, let
\begin{equation}
\xi_{kn} = \frac{w_{kn}(1+\tau_{kn})}{\ln 2}
\label{eq:xi}
\end{equation}
denote the weight of user $k$ of cluster $n$, let
$d_{jm,in} = \mathbf{a}_{jm}^{\mathsf T}\bm{\Theta}_n\mathbf{H}_n\mathbf{u}_{in}$,
with $\mathbf{a}_{jm} = \mathbf{G}_{nm}^{*}\bm{\Theta}_m^{\mathsf T}\mathbf{g}_{jm}^{*}$,
denote the effective gain from user $i$ of cluster $n$ to user $j$ of cluster $m$ through the inter-RIS path, and let
$\tilde{\mathbf{M}}_{jm} = \mathbf{G}_{nm}\bm{\Theta}_m^{\mathsf H}\mathbf{g}_{jm}
\mathbf{g}_{jm}^{\mathsf H}\bm{\Theta}_m\mathbf{G}_{nm}^{\mathsf H}$.
Finally, let $\bm{\Gamma}_n$ be the matrix with entries
\begin{equation}
[\bm{\Gamma}_n]_{ij} =
\begin{cases}
\dfrac{[\bm{\Theta}_n]_{ij}}{|[\bm{\Theta}_n]_{ij}| + \epsilon},
  & i \neq j,\\[8pt]
0, & i = j,
\end{cases}
\label{eq:grad_omega}
\end{equation}
where $\epsilon_0 > 0$ is a small constant ($10^{-12}$ in our
implementation) that guards against division by zero where an entry vanishes.

\begin{proposition}
\label{thm:gradient}
For fixed $\bm{\Theta}_m$, precoders and auxiliaries $(\bm{\tau},\bm{\zeta})$, the Euclidean gradient of \eqref{eq:surrogate} with respect to $\bm{\Theta}_n$ is given by \eqref{eq:egrad} at the top of the next page, where $\lambda\bm{\Gamma}_n$ is a subgradient of the sparsity penalty \eqref{eq:sparsity}, equal to its gradient wherever all off-diagonal entries of
$\bm{\Theta}_n$ are nonzero.
\end{proposition}

\begin{IEEEproof}
See Appendix~\ref{app:gradient}.
\end{IEEEproof}

Proposition~\ref{thm:gradient} shows how each impairment enters the gradient. When $\mathbf{Z}_{nm}=\mathbf{0}$, only the cross-cluster term, the $\tilde{\mathbf{c}}_{jm}$ terms, and $\mathbf{R}_{mn}$ vanish. The cross-cluster term makes the problem non-separable across the two surfaces, and the last two terms of~\eqref{eq:egrad} come from the reciprocity and sparsity penalties. For the diagonal architecture, the gradient with respect to the diagonal entries of $\bm{\Theta}_n$ is the diagonal of~\eqref{eq:egrad}, and the penalty terms vanish identically (Remark~\ref{rem:unified}).

\begin{figure*}[!t]
\normalsize
\begin{equation}
\begin{split}
\nabla_{\bm{\Theta}_n}\hat{F}
&= 2\sum_{k=1}^{K_n}\xi_{kn}\Big[
  \sqrt{p_{kn}}\,\zeta_{kn}\,\mathbf{g}_{kn}\mathbf{u}_{kn}^{\mathsf H}
  \mathbf{H}_n^{\mathsf H}
  - |\zeta_{kn}|^2\Big(\sum_{i=1}^{K_n} p_{in}
  \big(\mathbf{e}_{kn}^{\mathsf H}\mathbf{u}_{in}\big)
  \mathbf{g}_{kn}\mathbf{u}_{in}^{\mathsf H}\mathbf{H}_n^{\mathsf H}
  + \sum_{j=1}^{K_m} p_{jm}
  \big(\mathbf{g}_{kn}^{\mathsf H}\bm{\Theta}_n
  \tilde{\mathbf{c}}_{jm}\big)
  \mathbf{g}_{kn}\tilde{\mathbf{c}}_{jm}^{\mathsf H} \\
&\qquad + \mathbf{g}_{kn}\mathbf{g}_{kn}^{\mathsf H}\bm{\Theta}_n
  \big(A_n\sigma_n^2\mathbf{R}_n + \tilde{\mathbf{R}}_{mn}\big)
  \Big)\Big]
  - 2\sum_{j=1}^{K_m}\xi_{jm}|\zeta_{jm}|^2\Big(
  \sum_{i=1}^{K_n} p_{in}\,d_{jm,in}\,\mathbf{a}_{jm}^{*}
  \big(\mathbf{H}_n\mathbf{u}_{in}\big)^{\mathsf H}
  + A_n\sigma_n^2\,\tilde{\mathbf{M}}_{jm}
  \bm{\Theta}_n\mathbf{R}_n\Big) \\
&\quad - 4\nu\big(\bm{\Theta}_n - \bm{\Theta}_n^{\mathsf T}\big)
  - \lambda\,\bm{\Gamma}_n .
\end{split}
\label{eq:egrad}
\end{equation}
\hrulefill
\vspace*{4pt}
\end{figure*}
 

\subsection{AO with RCG}
\label{subsec:rcg_steps}
Since the IRR terms couple the two surfaces, the scattering matrices cannot be designed jointly in a simple way. We therefore alternate between them. At every outer iteration, the precoders and the FP auxiliary variables are refreshed. $\bm{\Theta}_1$ is then updated with $\bm{\Theta}_2$ held fixed, and $\bm{\Theta}_2$ is updated with the new $\bm{\Theta}_1$. The precoder is refreshed once per outer iteration and held fixed during the updates of $\bm{\Theta}_1$ and $\bm{\Theta}_2$. Each update is an RCG ascent on $\hat F$ over a single manifold $\mathcal{M}_n$, in which the other surface enters only through quantities that do not depend on $\bm{\Theta}_n$. The Euclidean gradient \eqref{eq:egrad} generally points off the manifold $\mathcal{M}_n$ of \eqref{eq:P2b}. Following \cite{absil,fidanovski2026reciprocal}, the Riemannian gradient is its projection onto the tangent space at $\bm{\Theta}_n$ as
\begin{equation}
\mathbf{r}_n \triangleq \operatorname{grad}_{\mathcal{M}_n}\hat{F}(\bm{\Theta}_n)
= \nabla_{\bm{\Theta}_n}\hat{F}
- \bm{\Theta}_n\,\mathrm{sym}\big(\bm{\Theta}_n^{\mathsf{H}}
  \nabla_{\bm{\Theta}_n}\hat{F}\big),
\label{eq:rgrad}
\end{equation}
where $\mathrm{sym}(\mathbf{A}) = \tfrac{1}{2}(\mathbf{A}+\mathbf{A}^{\mathsf{H}})$. For the diagonal architecture, with $\bm{\theta}_n$ the diagonal of $\bm{\Theta}_n$ and $\mathbf{d}_n$ the diagonal of \eqref{eq:egrad}, the projection onto the tangent space of the complex circle manifold is
$\mathbf{r}_n = \mathbf{d}_n - \Re\{\mathbf{d}_n \odot \bm{\theta}_n^{*}\}\odot\bm{\theta}_n$ where $\odot$ denotes the element-wise product. 

The search direction combines the current Riemannian gradient with the previous direction through the Polak-Ribi\`ere rule
\begin{equation}
\begin{split}
\bm{\Xi}^{(t)} &= \mathbf{r}^{(t)} + \kappa^{(t)}\bm{\Xi}^{(t-1)},\\
\kappa^{(t)} &= \max\left\{0,\
\frac{\langle \mathbf{r}^{(t)},\,
\mathbf{r}^{(t)} - \mathbf{r}^{(t-1)}\rangle}
{\|\mathbf{r}^{(t-1)}\|_F^2}\right\}.
\end{split}
\label{eq:pr}
\end{equation}
The Riemannian gradient is followed by a retraction, which maps a step taken in the tangent space back onto the manifold. For the fully connected architecture, the retraction at $\bm{\Theta}_n$ is
\begin{equation}
\mathcal{R}_{\bm{\Theta}_n}(\bm{\xi})
= \mathbf{Q}\big(\bm{\Theta}_n + \bm{\xi}\big),
\label{eq:retract}
\end{equation}
where $\bm{\xi}$ is a tangent vector at $\bm{\Theta}_n$, i.e., the step taken along the ascent direction, and $\mathbf{Q}(\cdot)$ returns the Q factor of the QR decomposition of $\bm{\Theta}_n + \bm{\xi}$ \cite{absil}. Since the Q factor is a unitary matrix, $\mathcal{R}_{\bm{\Theta}_n}(\bm{\xi}) \in \mathcal{U}(L_n^2,L_n^2;\mathbb{C})$, so every iterate satisfies the unitarity condition \eqref{eq:stiefel} to within numerical precision. For the diagonal architecture, the retraction reduces to the entrywise normalization
\begin{equation}
\mathcal{R}_{\bm{\theta}_n}(\bm{\xi})
= \big(\bm{\theta}_n+\bm{\xi}\big)\oslash\big|\bm{\theta}_n+\bm{\xi}\big|,
\label{eq:retract_sc}
\end{equation}
which keeps every entry on the unit circle, so that $\mathrm{diag}(\bm{\theta}_n)\in\mathcal{C}_1^{L_n^2}$. Here $\oslash$ denotes the element-wise division. The step size $\mu^{(t)}$ is chosen by backtracking on the penalized objective $F$. Starting from $\mu_0$, it is multiplied by a shrink factor $\delta\in(0,1)$ until $F$ increases, for at most $N_{\mathrm{ls}}$ trials. The retraction \eqref{eq:retract} preserves unitarity but not symmetry, so on termination $\bm{\Theta}_n$ satisfies \eqref{eq:stiefel} exactly, while the symmetry condition in \eqref{eq:set_fc} holds only to the accuracy permitted by the penalty weight $\nu$. We therefore apply a final projection that restores reciprocity exactly without sacrificing losslessness \cite{fidanovski2026reciprocal}. The complete procedure is summarized
in Algorithm~\ref{alg:rcg}.

\begin{algorithm}[t]
\caption{Proposed Alternating RCG for Interference-Aware RIS Design}
\label{alg:rcg}
\begin{algorithmic}[1]
\Require $\mathbf{H}_n$, $\mathbf{g}_{kn}$, $\mathbf{G}_{mn}$,
  $\mathbf{R}_n$, $A_n\sigma_n^2$, $\sigma_w^2$, $w_{kn}$, $p_{kn}$,
  $\nu$, $\delta$, $\lambda$, $\mu_0$, $N_{\mathrm{ls}}$, $I_{\max}$,
  $J_{\max}$, $\varepsilon$, architecture
  $\in \{\mathrm{FC}, \mathrm{SC}\}$
\Ensure Optimized scattering matrices
  $\bm{\Theta}_1^{\mathrm{opt}}$, $\bm{\Theta}_2^{\mathrm{opt}}$
\Statex \textbf{Initialize:} $\bm{\Theta}_n = \mathbf{I}_{L_n^2}$
  (FC) or $\bm{\theta}_n = \mathbf{1}$ (SC), $n = 1,2$
\For{$i = 0$ \textbf{to} $I_{\max}-1$}
  \State Compute precoders $\mathbf{U}_n$, $n=1,2$.
  \State Compute FP auxiliary variables $\tau_{kn}$ and $\zeta_{kn}$,
    $\forall k,n$, using \eqref{eq:tau}, \eqref{eq:y}
    \label{ln:aux_outer}
  \For{$n = 1$ \textbf{to} $2$} \label{ln:block}
    \State Compute Euclidean gradient using \eqref{eq:egrad}
    \State Compute Riemannian gradient $\mathbf{r}^{(0)}$ using \eqref{eq:rgrad}
    \State Set initial search direction
      $\bm{\Xi}^{(0)} = \mathbf{r}^{(0)}$ \label{ln:reset}
    \For{$t = 0$ \textbf{to} $J_{\max}-1$}
      \State Compute $\mu^{(t)}$ via backtracking line search and update
        $\bm{\Theta}_n = \mathcal{R}_{\bm{\Theta}_n}
        (\mu^{(t)}\bm{\Xi}^{(t)})$ using \eqref{eq:retract} or
        \eqref{eq:retract_sc} \label{ln:ls}
      \State Compute new FP auxiliary variables $\tau_{kn}$ and
        $\zeta_{kn}$, $\forall k,n$, using \eqref{eq:tau}, \eqref{eq:y}
        \label{ln:aux_inner}
      \State Compute new Riemannian gradient $\mathbf{r}^{(t+1)}$
        using \eqref{eq:egrad}, \eqref{eq:rgrad} \label{ln:rgrad}
      \State Compute $\kappa^{(t+1)}$ using \eqref{eq:pr} \label{ln:pr}
      \State Update direction:
        $\bm{\Xi}^{(t+1)} = \mathbf{r}^{(t+1)}
        + \kappa^{(t+1)}\bm{\Xi}^{(t)}$
    \EndFor
  \EndFor
  \State Compute new objective $F^{(i)}$ using \eqref{eq:F}
  \If{$i > 0$ \textbf{and} $|F^{(i)} - F^{(i-1)}| < \varepsilon$}
    \label{ln:conv}
    \State \textbf{break}
  \EndIf
\EndFor
\If{architecture is FC} \label{ln:snap}
  \For{$n = 1$ \textbf{to} $2$}
    \State Symmetrize: $\bar{\bm{\Theta}}_n = \tfrac{1}{2}
      (\bm{\Theta}_n + \bm{\Theta}_n^{\mathsf{T}})$
    \State Perform SVD: $\bar{\bm{\Theta}}_n = \mathbf{V}_{\mathrm{L}}
      \bm{\Sigma}\mathbf{V}_{\mathrm{R}}^{\mathsf{H}}$
    \State Set $\bm{\Theta}_n^{\mathrm{opt}} = \mathbf{V}_{\mathrm{L}}
      \mathbf{V}_{\mathrm{R}}^{\mathsf{H}}$
  \EndFor
\Else
  \State Set $\bm{\Theta}_n^{\mathrm{opt}} = \bm{\Theta}_n$, $n = 1,2$
\EndIf
\State Compute final precoders $\mathbf{U}_n$ at
  $\bm{\Theta}_n^{\mathrm{opt}}$ 
\State \Return $\bm{\Theta}_1^{\mathrm{opt}}$, $\bm{\Theta}_2^{\mathrm{opt}}$
\end{algorithmic}
\end{algorithm}

\emph{Computational complexity.} Following \cite{nguyen2024jcasunfolding}, we count the complex multiplications of Algorithm~\ref{alg:rcg}, keeping the leading terms. For compactness, let $L_1^2 = L_2^2 = M$, $T_1 = T_2 = T$ and $K_1 = K_2 = K/2$. The quantities that do not depend on $\bm{\Theta}_n$, namely $\mathbf{H}_n\mathbf{U}_n$, the vectors $\tilde{\mathbf{c}}_{jm}$ and the matrix $\tilde{\mathbf{R}}_{mn}$, are formed once per gradient evaluation. The resulting costs are listed in Table~\ref{tab:complexity}. One evaluation of $F$, which also yields the FP auxiliaries \eqref{eq:tau} and \eqref{eq:y}, is dominated by forming the effective channels and the IRR paths of every user. The Euclidean gradient \eqref{eq:egrad} is dominated by the $M\times M$ products $\mathbf{g}_{kn}\mathbf{g}_{kn}^{\mathsf{H}}\bm{\Theta}_n\mathbf{R}_n$, $\mathbf{g}_{kn}\mathbf{g}_{kn}^{\mathsf{H}}\bm{\Theta}_n
\tilde{\mathbf{R}}_{mn}$ and $\tilde{\mathbf{M}}_{jm}\bm{\Theta}_n\mathbf{R}_n$, each costing
$\mathcal{O}(M^3)$ per user.

\begin{table}[t]
\centering
\caption{Number of Complex Multiplications in Algorithm~\ref{alg:rcg}}
\label{tab:complexity}
\footnotesize
\setlength{\tabcolsep}{3pt}
\begin{tabular}{|l|c|}
\hline
\textbf{Operation} & \textbf{Multiplications} \\
\hline
Precoders & $C_U \approx 2M^2T$ \\
$F$, FP auxiliaries \eqref{eq:tau}, \eqref{eq:y} & $C_F \approx KM^2(2T + K/2 + 6)$ \\
Eucl.\ gradient \eqref{eq:egrad} & $C_G \approx 4(K{+}1)M^3 + (K^2{+}5K{+}2T)M^2$ \\
Riem.\ gradient \eqref{eq:rgrad} & $C_P = 2M^3$ \\
Retraction \eqref{eq:retract} & $C_R \approx \tfrac{4}{3}M^3$ \\
Conj.\ direction \eqref{eq:pr} & $C_D = 3M^2$ \\
\hline
\end{tabular}
\end{table}

In each inner iteration, the gradient and its projection are computed once, while the line search evaluates $F$ at the current point and at up to $N_{\mathrm{ls}}$ trial points, each requiring a retraction, and the accepted trial point becomes the new iterate. The auxiliaries are then re-anchored. The cost of one inner iteration is therefore at most
\begin{equation}
C_{\mathrm{inner}} = C_G + C_P + (N_{\mathrm{ls}}+2)\,C_F
+ N_{\mathrm{ls}}\,C_R + C_D,
\label{eq:complexity}
\end{equation}
and, with an initial gradient and projection per surface, $2J_{\max}$ inner iterations, and the precoder, auxiliary and convergence-test computations performed once per outer iteration, the overall cost of Algorithm~\ref{alg:rcg} is at most
\begin{equation}
C_{\mathrm{RCG}} = I_{\max}\big(C_U + 2C_F + 2(C_G + C_P)
+ 2J_{\max}C_{\mathrm{inner}}\big).
\label{eq:complexity_total}
\end{equation}
For $M=25$, $T=2$, $K=4$ and $N_{\mathrm{ls}}=20$, the line search accounts for about $72\%$ of $C_{\mathrm{inner}}$. Removing the factor $N_{\mathrm{ls}}$ and replacing the data-dependent number of iterations with a fixed one is the purpose of the URGANet solver of Section~\ref{sec:unfolding}.

\section{Deep Unfolded Riemannian Gradient Ascent}
\label{sec:unfolding}

Algorithm~\ref{alg:rcg} solves \eqref{eq:P2} through its FP reformulation \eqref{eq:P3}, and the line search ensures that each block update does not decrease $F$ for fixed precoders and auxiliaries, but its computational cost and channel-dependent runtime limit its applicability in real-time operation. In \eqref{eq:complexity}, each inner iteration evaluates $F$ up to $N_{\mathrm{ls}}$ times in the line search. The number of iterations required for convergence varies from one channel realization to the next, and the entire procedure must be repeated for every realization within the channel coherence time. Deep unfolding \cite{deepunfolding} removes these costs by converting an iterative solver with a fixed number of iterations into a trainable architecture, whose parameters are learned offline and then reused at inference. Following \cite{nguyen2024jcasunfolding}, we preserve the operations of the underlying solver in every layer and treat only its step sizes as trainable, so that the learned solver remains as interpretable as the algorithm it
is derived from.

\subsection{From RCG to an Unfoldable Iteration}
\label{subsec:unfold_iter}

To unfold Algorithm~\ref{alg:rcg}, we change three of its components. The first two changes are required by unfolding, and the third is a design choice for better tractability. First, the backtracking line search selects $\mu^{(t)}$ through a discrete accept-or-reject test. Its output is piecewise constant in the channel, so it provides no useful gradient for training, and its cost is the factor $N_{\mathrm{ls}}$ in \eqref{eq:complexity}. We replace it with a step size $\mu_q$ that is fixed at inference and learned offline. Second, the stopping rule is replaced by a fixed number of layers $N_{\mathrm{layers}}$. Every channel realization then passes through the same $N_{\mathrm{layers}}$ layers, so each step size $\mu_q$ is trained on all channels in a batch, and the runtime of the solver is the same for every channel and known in advance. Third, the inner loop of Algorithm~\ref{alg:rcg}, which takes $J_{\max}$ steps on one surface before moving to the other, is reduced to a single step per surface.

Unfolding all $J$ inner steps would multiply both the number of trainable parameters and the depth of the computation graph by $J$. With higher $J$ inner steps, the gradients diverged although the forward pass remained well behaved, whereas a single inner step trained reliably. Since the search direction in Algorithm~\ref{alg:rcg} is reset at the start of each block (line~\ref{ln:reset}), a single inner step also removes the conjugate direction update. Each layer therefore refreshes the precoders and the auxiliaries and then updates $\bm{\Theta}_1$ and $\bm{\Theta}_2$ once each, along their Riemannian gradients. With these changes, the update of surface $n$ in layer $q$ is
\begin{equation}
\bm{\Theta}_n^{(q+1)}
= \mathcal{R}_{\bm{\Theta}_n^{(q)}}\big(\mu_q\,\mathbf{r}_n^{(q)}\big),
\label{eq:unfold_update}
\end{equation}
where $\mathbf{r}_n^{(q)}$ is the Riemannian gradient in \eqref{eq:rgrad}, and $\mathcal{R}$ is the retraction \eqref{eq:retract} for the FC architecture and the entrywise normalization \eqref{eq:retract_sc} for the SC architecture. The precoders are computed once at the start of each layer and held fixed, while the FP auxiliaries are re-anchored after each surface update. Hence, for $n=2$, $\mathbf{r}_2^{(q)}$ is evaluated at the updated $\bm{\Theta}_1^{(q+1)}$, which means that the two surfaces are updated sequentially within each layer, as in Algorithm~\ref{alg:rcg}. Every operation in \eqref{eq:unfold_update}, namely the gradient \eqref{eq:egrad}, the projection \eqref{eq:rgrad}, and the retraction, is available in closed form and differentiable with respect to $\mu_q$, which allows the step sizes to be trained by backpropagation through the $N_{\mathrm{layers}}$ layers. Without the line search, a single layer is not guaranteed to increase $F$ on every realization. This is the essential difference between the two solvers. The line search chooses each step greedily for the current iterate of the current realization, whereas the learned step sizes are chosen for their effect on the final iterate across realizations, as described in Section~\ref{subsec:unfold_train}.

\subsection{Model Structure}
\label{subsec:unfold_model}

\begin{figure*}[t]
\centering
    \includegraphics[scale=0.8]{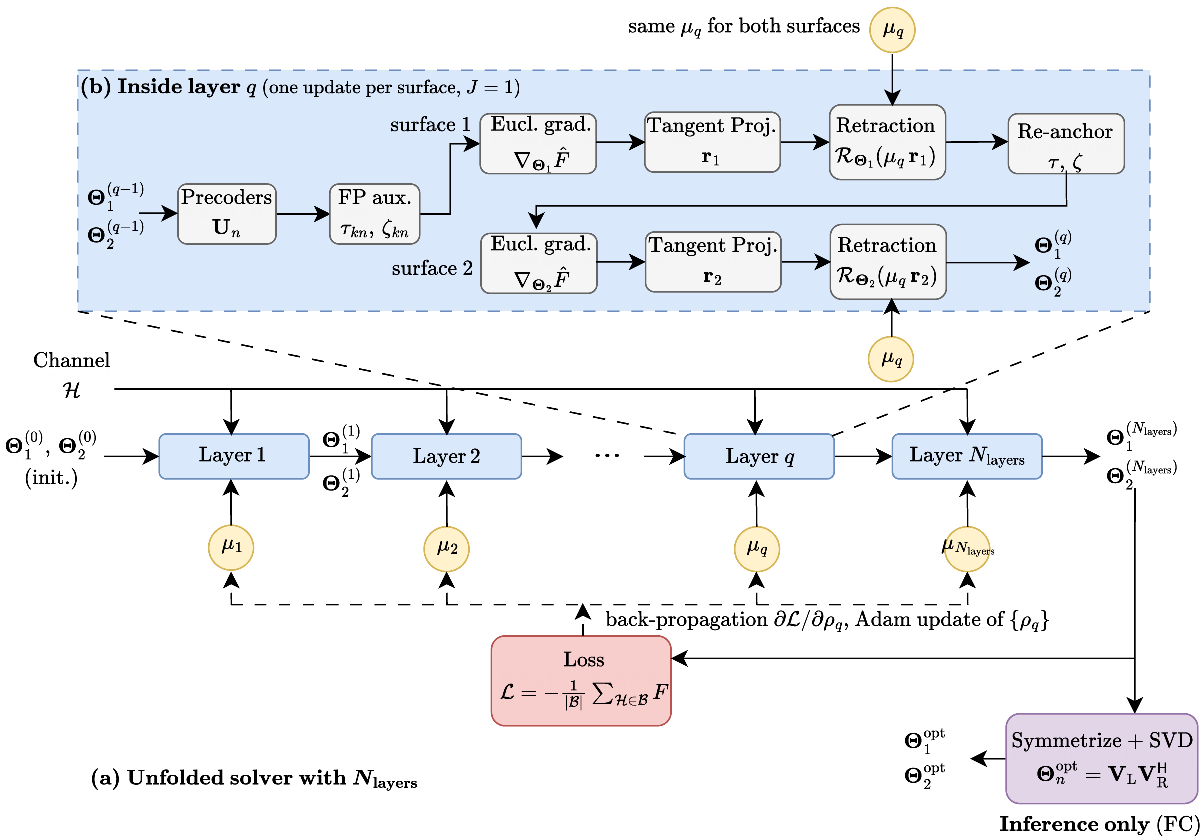}
\caption{Structure of the proposed URGANet solver. (a)~The $N_{\mathrm{layers}}$ layers of Algorithm~\ref{alg:unfold}, each with a single trainable step size $\mu_q = e^{\rho_q}$ and the channel realization $\mathcal{H}$ as input.  (b)~Operations within layer $q$} \label{fig:unfold}
\end{figure*}

The structure of the URGANet solver is illustrated in Fig.~\ref{fig:unfold}. The model comprises $N_{\mathrm{layers}}$ layers, each corresponding to one iteration of the solver over both surfaces. It takes as input a channel realization
$\mathcal{H} = \{\mathbf{H}_n, \mathbf{g}_{kn}, \mathbf{G}_{mn}\}$
together with the fixed system quantities, and outputs
$(\bm{\Theta}_1^{(N_{\mathrm{layers}})}, \bm{\Theta}_2^{(N_{\mathrm{layers}})})$. As shown in
Fig.~\ref{fig:unfold}(b), layer $q$ first computes the MMSE precoders and the FP auxiliaries by \eqref{eq:tau} and \eqref{eq:y}. It then updates $\bm{\Theta}_1$ by \eqref{eq:unfold_update}, through the Euclidean gradient \eqref{eq:egrad}, its projection \eqref{eq:rgrad}
onto the tangent space and the retraction, recomputes the auxiliaries at the new $\bm{\Theta}_1$, as explained in Section~\ref{subsec:rcg_steps}, and updates $\bm{\Theta}_2$ in the
same way.

The trainable parameters are the step sizes $\bm{\mu} = \{\mu_q\}_{q=0}^{N_{\mathrm{layers}}-1}$, one per layer and shared by the two surfaces. To keep them positive without imposing a constraint on the optimizer, each is parameterized through its logarithm,
\begin{equation}
\mu_q = e^{\rho_q}, \qquad q = 0,\dots,N_{\mathrm{layers}}-1,
\label{eq:mu_param}
\end{equation}
and $\bm{\rho} = \{\rho_q\}_{q=0}^{N_{\mathrm{layers}}-1}$ are trained, starting from a common initial value $\mu_q = \mu_{\mathrm{init}}$ in every layer. Under this parameterization, an additive update of $\rho_q$ scales $\mu_q$ multiplicatively, which suits a quantity that may need to vary substantially across layers. The model therefore carries $N_{\mathrm{layers}}$ scalar parameters, with no learned weight matrices and no added activation functions. Every operation it performs is an operation of the iterative solver, and the learned values $\bm{\mu}$ can be read directly as a step size to be used at each iteration.

\subsection{Training}
\label{subsec:unfold_train}

The model is trained to solve the same problem as Algorithm~\ref{alg:rcg}. Its loss is the negative penalized objective at the output of the last layer, before the terminal projection, averaged over a minibatch $\mathcal{B}$ of channel realizations,
\begin{equation}
\mathcal{L}(\bm{\rho})
= -\frac{1}{|\mathcal{B}|}\sum_{\mathcal{H}\in\mathcal{B}}
F\big(\bm{\Theta}_1^{(N_{\mathrm{layers}})},\bm{\Theta}_2^{(N_{\mathrm{layers}})};\mathcal{H}\big),
\label{eq:loss}
\end{equation}
where $F$ is given by \eqref{eq:F}, evaluated with the precoders
recomputed at $(\bm{\Theta}_1^{(N_{\mathrm{layers}})},\bm{\Theta}_2^{(N_{\mathrm{layers}})})$. The loss \eqref{eq:loss} is a function of all step sizes
$\{\mu_q\}_{q=0}^{N_{\mathrm{layers}}-1}$, since the output
$(\bm{\Theta}_1^{(N_{\mathrm{layers}})},\bm{\Theta}_2^{(N_{\mathrm{layers}})})$ depends on every intermediate iterate $\{\bm{\Theta}_1^{(q)},\bm{\Theta}_2^{(q)}\}_{q=0}^{N_{\mathrm{layers}}-1}$, each of which is produced by \eqref{eq:unfold_update} with its own $\mu_q$. The model is therefore trained to select the step sizes that yield the best objective within $N_{\mathrm{layers}}$ layers \cite{nguyen2024jcasunfolding}. Training on $F$ rather than on the WSR $R$ serves two purposes. First, it makes the URGANet and Algorithm~\ref{alg:rcg} solvers of the same problem \eqref{eq:P2}, with the same $\nu$ and $\lambda$, so that their outputs can be compared directly. Second, the symmetry penalty in $F$ drives the pre-projection output close to a symmetric matrix, so that the terminal projection changes it only slightly and $F$ evaluated before the projection closely reflects the performance of the deployed design. The projection can therefore be kept out of the training graph. This matters because the projection computes the singular value decomposition (SVD) of the symmetrized output, and automatic differentiation propagates gradients through its singular vectors. The derivatives of these vectors contain factors of the form $1/(s_i^2 - s_j^2)$, where $s_i$ is the $i$-th singular value of the symmetrized output. Since this matrix is close to unitary, all its singular values are close to one, which makes these factors become very large, and the gradient becomes numerically unreliable. The projection is therefore applied only at inference.

The training is unsupervised, since \eqref{eq:loss} requires no optimal scattering matrices as labels, only channel realizations drawn from the model of Section~\ref{sec:system}. We use a fixed training set of $N_{\mathrm{tr}}$ realizations, generated independently of the test set, and train by minibatch with the Adam optimizer, drawing the minibatches from a fresh random permutation of the training set at each epoch. The gradient $\partial\mathcal{L}/\partial\rho_q$ is obtained by automatic differentiation through all layers from $q$ to $N_{\mathrm{layers}}-1$, including the QR decomposition-based retractions, the matrix inversions of the MMSE precoder, and the auxiliary updates. Since $\mu_q$ affects every subsequent iterate, its gradient accounts for the effect of layer $q$ on the final output rather than on the immediate increase of $F$ alone. Training progress is monitored through $F$ itself, evaluated after every epoch on the training set, starting from the untrained model. The post-projection rate on the test channels is reserved for evaluation. As in Algorithm~\ref{alg:rcg}, the transmit powers are fixed during training at the full-connection allocation, i.e., \eqref{eq:power_alloc} with $c_n = c_n^{\mathrm{full}}$, and the network pruning of Section~\ref{subsec:power}, followed by the reallocation \eqref{eq:power_alloc} with the pruned $c_n$, is applied to the output of both solvers in the same way. The training hyperparameters are listed in Section~\ref{sec:results}.

\subsection{Overall Algorithm and Complexity}
\label{subsec:unfold_alg}

\begin{algorithm}[t]
\caption{Proposed URGANet for Interference-Aware RIS Design}
\label{alg:unfold}
\begin{algorithmic}[1]
\Require $\mathbf{H}_n$, $\mathbf{g}_{kn}$, $\mathbf{G}_{mn}$,
  $\mathbf{R}_n$, $A_n\sigma_n^2$, $\sigma_w^2$, $w_{kn}$, $p_{kn}$,
  $\nu$, $\lambda$, trained step sizes $\{\mu_q\}_{q=0}^{N_{\mathrm{layers}}-1}$,
  architecture $\in \{\mathrm{FC}, \mathrm{SC}\}$
\Ensure Optimized scattering matrices
  $\bm{\Theta}_1^{\mathrm{opt}}$, $\bm{\Theta}_2^{\mathrm{opt}}$
\Statex \textbf{Initialize:} $\bm{\Theta}_n^{(0)} = \mathbf{I}_{L_n^2}$
  (FC) or $\bm{\theta}_n^{(0)} = \mathbf{1}$ (SC), $n = 1,2$
\For{$q = 0$ \textbf{to} $N_{\mathrm{layers}}-1$}
  \State Compute precoders $\mathbf{U}_n$, $n = 1,2$. \label{ln:u_prec}
  \State Compute FP auxiliary variables $\tau_{kn}$ and $\zeta_{kn}$,
    $\forall k,n$, using \eqref{eq:tau}, \eqref{eq:y}
  \For{$n = 1$ \textbf{to} $2$}
    \For{$t = 0$ \textbf{to} $J-1$, \textbf{where} $J = 1$ (single inner iteration)}
      \State Compute Riemannian gradient $\mathbf{r}_n^{(q)}$ using
        \eqref{eq:egrad}, \eqref{eq:rgrad}
      \State Update $\bm{\Theta}_n^{(q+1)}
        = \mathcal{R}_{\bm{\Theta}_n^{(q)}}(\mu_q\mathbf{r}_n^{(q)})$
        using \eqref{eq:unfold_update} \label{ln:u_step}
      \State Re-anchor $\tau_{kn}$ and $\zeta_{kn}$, $\forall k,n$, using
        \eqref{eq:tau}, \eqref{eq:y} \label{ln:u_aux}
    \EndFor
  \EndFor
\EndFor
\If{architecture is FC}
  \For{$n = 1$ \textbf{to} $2$}
    \State Symmetrize: $\bar{\bm{\Theta}}_n = \tfrac{1}{2}
      \big(\bm{\Theta}_n^{(N_{\mathrm{layers}})} + (\bm{\Theta}_n^{(N_{\mathrm{layers}})})^{\mathsf{T}}\big)$
    \State Perform SVD: $\bar{\bm{\Theta}}_n = \mathbf{V}_{\mathrm{L}}
      \bm{\Sigma}\mathbf{V}_{\mathrm{R}}^{\mathsf{H}}$
    \State Set $\bm{\Theta}_n^{\mathrm{opt}} = \mathbf{V}_{\mathrm{L}}
      \mathbf{V}_{\mathrm{R}}^{\mathsf{H}}$
  \EndFor
\Else
  \State Set $\bm{\Theta}_n^{\mathrm{opt}} = \bm{\Theta}_n^{(N_{\mathrm{layers}})}$,
    $n = 1,2$
\EndIf
\State Compute final precoders $\mathbf{U}_n$ at
  $\bm{\Theta}_n^{\mathrm{opt}}$
\State \Return $\bm{\Theta}_1^{\mathrm{opt}}$,
  $\bm{\Theta}_2^{\mathrm{opt}}$
\end{algorithmic}
\end{algorithm}

The inference procedure, illustrated in Fig.~\ref{fig:unfold}, is summarized in Algorithm~\ref{alg:unfold}. It takes the same channel and system inputs as Algorithm~\ref{alg:rcg} and produces the same outputs, but differs from it in three respects. First, the line search is replaced by the trained step sizes $\{\mu_q\}$. Second, each surface takes a single gradient step per layer, so no conjugate direction is formed. Third, the procedure always stops after $N_{\mathrm{layers}}$ layers instead of on a convergence test. The re-anchoring in line~\ref{ln:u_aux} after the update of $\bm{\Theta}_2$ does not affect the output. The auxiliaries are not used again until the next layer, which recomputes them after refreshing the precoders. This step can therefore be omitted during implementation. As with Algorithm~\ref{alg:rcg}, the same procedure applies to both architectures, in accordance with Remark~\ref{rem:unified}. For the diagonal RIS, the projection onto the complex circle manifold given after \eqref{eq:rgrad} and the retraction \eqref{eq:retract_sc} are used. The penalties vanish in this case, and the loss in \eqref{eq:loss} reduces to $-R$, with no terminal projection required.

\emph{Computational complexity.} 
With the operation costs of
Table~\ref{tab:complexity}, each layer of Algorithm~\ref{alg:unfold} computes the precoders once, evaluates the FP auxiliaries twice, at the start of the layer and after the update of $\bm{\Theta}_1$, and performs one gradient step on each surface, consisting of the Euclidean gradient, its projection, and a retraction. The cost of one layer is therefore
\begin{equation}
C_{\mathrm{layer}} = C_U + 2C_F + 2\big(C_G + C_P + C_R\big),
\label{eq:complexity_layer}
\end{equation}
and the inference cost of Algorithm~\ref{alg:unfold} is
\begin{equation}
\begin{split}
C_{\mathrm{DU}} &= N_{\mathrm{layers}}\,C_{\mathrm{layer}} + C_U \\
&= \mathcal{O}\Big(N_{\mathrm{layers}}\big(KM^3 + K^2M^2 + KM^2(T+K)\big)\Big),
\end{split}
\label{eq:complexity_unfold}
\end{equation}
up to the $\mathcal{O}(M^3)$ cost of the terminal projection. Compared with \eqref{eq:complexity_total}, the URGANet solver removes the factor $N_{\mathrm{ls}}$ and replaces the up to $2I_{\max}J_{\max}$ inner iterations of Algorithm~\ref{alg:rcg} by $2N_{\mathrm{layers}}$ gradient steps. For the parameters of Section~\ref{subsubsec:setup}, $C_{\mathrm{URGANet}}$ is about $70$ times smaller than the worst-case $C_{\mathrm{RCG}}$. Equally important for deployment, $C_{\mathrm{URGANet}}$ is fixed. Since the number of layers is independent of the channel realization, the latency of Algorithm~\ref{alg:unfold} is known in advance, whereas the latency of Algorithm~\ref{alg:rcg} depends on the number of iterations required by the stopping rule.

Training requires a forward and a backward pass through the $N_{\mathrm{layers}}$ layers, followed by one evaluation of the loss \eqref{eq:loss}, for every training channel in every epoch. Since the backward pass of reverse-mode differentiation typically costs about twice as much as the forward pass \cite{griewank2008evaluating}, the training cost is approximately $3EN_{\mathrm{tr}}C_{\mathrm{DU}}$ for $E$ epochs. This cost is incurred once, offline, for a given system configuration (number of elements, users, power budget, $\nu$, $\lambda$ and channel statistics), and is not repeated at inference. A change in these quantities requires retraining the $N_{\mathrm{layers}}$ step sizes.

\section{Simulation and Numerical Results}
\label{sec:results}

In this section, we evaluate the proposed RCG solver and URGANet in the two-cluster scenario of Section~\ref{sec:system}. For ease of presentation and considering the computational complexity, a two-cluster setup is considered, although the proposed algorithms can be extended to any number of clusters. After describing the simulation setup in Section~\ref{subsubsec:setup}, we first compare the solvers without any connection cost in Section~\ref{subsubsec:conv}. We then include the circuit power of the connections and examine the effect of the sparsity penalty in Section~\ref{subsubsec:sparsity}, and finally study how the surface size and the power budget affect pruning and the achievable rate in Sections~\ref{subsubsec:size} and~\ref{subsubsec:power}.

\subsection{Simulation Setup}
\label{subsubsec:setup}

We consider the two-cluster deployment with the following three-dimensional geometry, with all coordinates in meters. BS~1 and
BS~2 are located at $(0,0,4)$ and $(28,0,4)$, respectively. In cluster~1, RIS~1 is placed at $(5,10,4)$ and its two users at $(13,5,1.5)$ and $(13,0,1.5)$. In cluster~2, RIS~2 is placed at $(23,10,4)$ and its users at $(15,5,1.5)$ and $(15,0,1.5)$. Each BS has $T_{\mathrm{n}}=2$ antennas and serves $K_n=2$ users, and all user weights are $w_{kn}=1$. The channels follow the spatially correlated model of Section~\ref{sec:system}, and the training and test channel realizations are drawn independently from it. Both solvers are evaluated on the same $N_{\mathrm{test}}$ test realizations and start from the same initial scattering matrices. The remaining parameters are listed in Table~\ref{tab:params} and are used in all simulations unless stated otherwise.

\begin{table}[t]
\centering
\caption{Simulation Parameters}
\label{tab:params}
\begin{tabular}{|l|l|l|}
\hline
\textbf{Parameter} & \textbf{Description} & \textbf{Value} \\
\hline
\multicolumn{3}{|c|}{\textit{System}} \\
\hline
$T_n$ & BS antennas & $2$ \\
$K_n$ & Users per cluster & $2$ \\
$\lambda_{\mathrm{c}}$ & Carrier wavelength & $0.1$~m \\
$A_n$ & Reference element area & $6.25\times10^{-4}$~m$^2$ \\
$A_n\sigma_n^2$ & EMI power & $-65$~dBm \\
$N_0$ & Noise power spectral density & $-174$~dBm/Hz \\
$\sigma_w^2$ & Noise power & $-114$~dBm \\ 
$\alpha$ & Path-loss exponent & $2.5$ \\   
$P_{\mathrm{e}}$ & Power per circuit & $1$~mW \\
$Z_0$ & Reference impedance & $50\,\Omega$ \\
$h_{\mathrm{BS}}$, $h_{\mathrm{RIS}}$, $h_{\mathrm{UE}}$ & Heights of BSs, RISs, UEs & $4$, $4$, $1.5$~m \\
\hline
\multicolumn{3}{|c|}{\textit{URGANet training}} \\
\hline
$N_{\mathrm{layers}}$ & Number of layers                  & 50 \\
$N_{\mathrm{tr}}$     & Training channel realizations     & 500 \\
$E$                   & Number of epochs                  & 50 \\
$|\mathcal{B}|$                   & Batch size                        & 8 \\
--                    & Optimizer                         & Adam \\
--                & Learning rate                     & 0.003 \\
$\mu_{\mathrm{init}}$ & Initial step size                 & 0.5 \\
\hline
\multicolumn{3}{|c|}{\textit{Algorithms}} \\
\hline
$\nu$, $\lambda$ & Symmetry, sparsity weights & $1$, $0.05$ \\
$N_{\mathrm{ls}}$ & Line search (RCG) & $20$ \\
$I_{\max}$, $J_{\max}$, $\varepsilon$ & RCG iterations, tolerance & $50$, $20$, $10^{-4}$ \\
$N_{\mathrm{test}}$ & Test channel realizations & $1000$ \\
\hline
\end{tabular}
\end{table}

\subsection{Convergence and Complexity}
\label{subsubsec:conv}
 
\begin{figure}[t]
    \centering
    \includegraphics[scale=0.385]{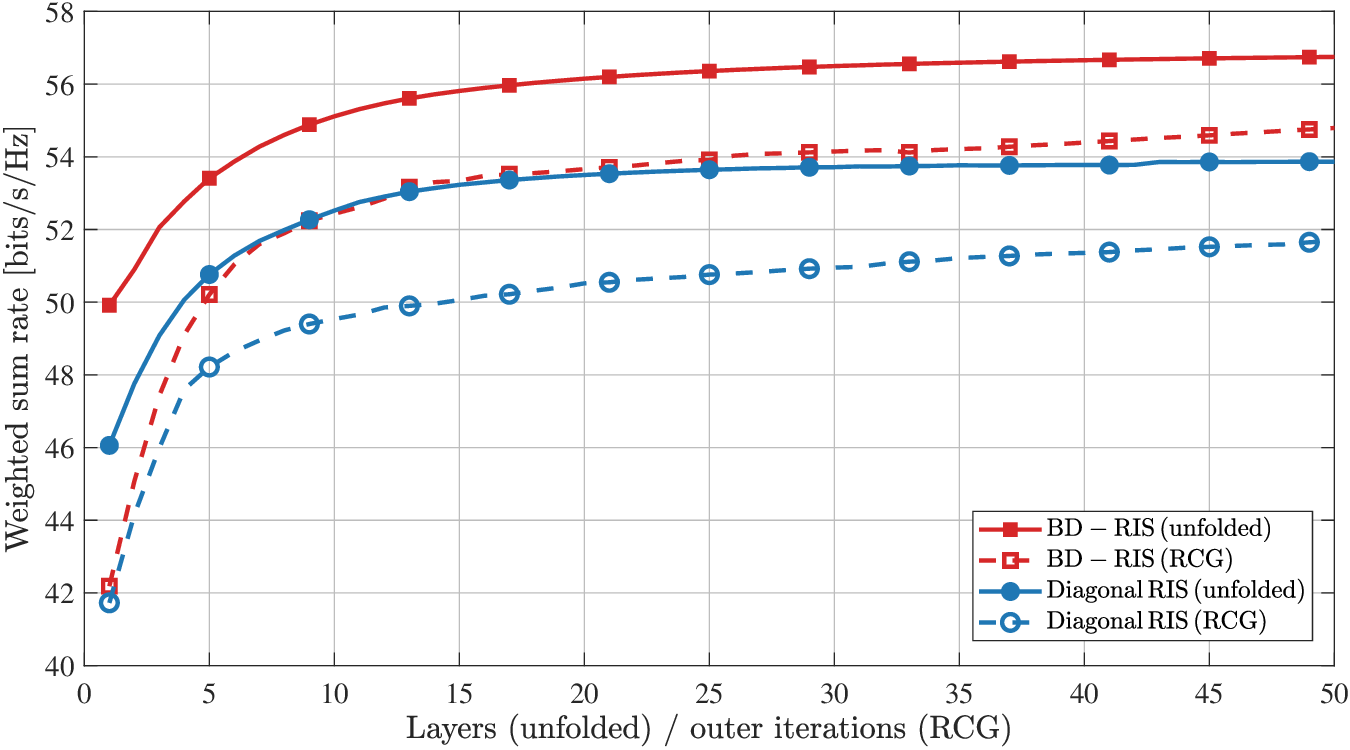}
    \caption{Convergence of URGANet (layers) and RCG (outer iterations) for the BD-RIS and the diagonal RIS without circuit power consumption ($L_n^2=25$, $P_n=30$~dBm, $\lambda=0$).}
    \label{fig:result1}
\end{figure}

Without a connection cost and with $\lambda=0$, no sparsity control is applied, and the BD-RIS remains fully connected. As shown in Fig.~\ref{fig:result1} with $L_n^2=25$, the BD-RIS outperforms the diagonal RIS for both solvers, achieving about $5\%$ higher WSR with URGANet after $50$ layers. The gain arises from the inter-element connections, which give the BD-RIS more freedom to shape the reflected signal and to suppress the EMI and the IRR. For both architectures, URGANet also converges faster and reaching a WSR that is with in $1\%$ of its final value after $25$ layers.

This advantage comes at a much lower cost, as quantified in Table~\ref{tab:cost} for $L_n^2=25$, $T_n=2$ and $K_1+K_2=4$. Within $I_{\max}=50$ outer iterations, RCG updates each surface $1000$ times, which requires $1050$ Euclidean gradients and up to $20{,}000$ retractions per surface. URGANet instead updates each surface once per layer, i.e., $50$ times, with $50$ gradients, $50$ retractions and no line search. Using the costs in Table~\ref{tab:complexity}, one RCG inner iteration requires about $1.45\times10^{6}$ complex multiplications, $72\%$ of which are due to the line search, and one outer iteration about $5.87\times10^{7}$, whereas one layer of URGANet requires about $8.4\times10^{5}$. Since about $10$ layers of URGANet already exceed the WSR of RCG after $50$ outer iterations, the reduction at the same WSR is about $99\%$.

\subsection{Effect of Circuit Power and Sparsity}
\label{subsubsec:sparsity}
 
\begin{figure}[t]
    \centering
    \includegraphics[scale=0.385]{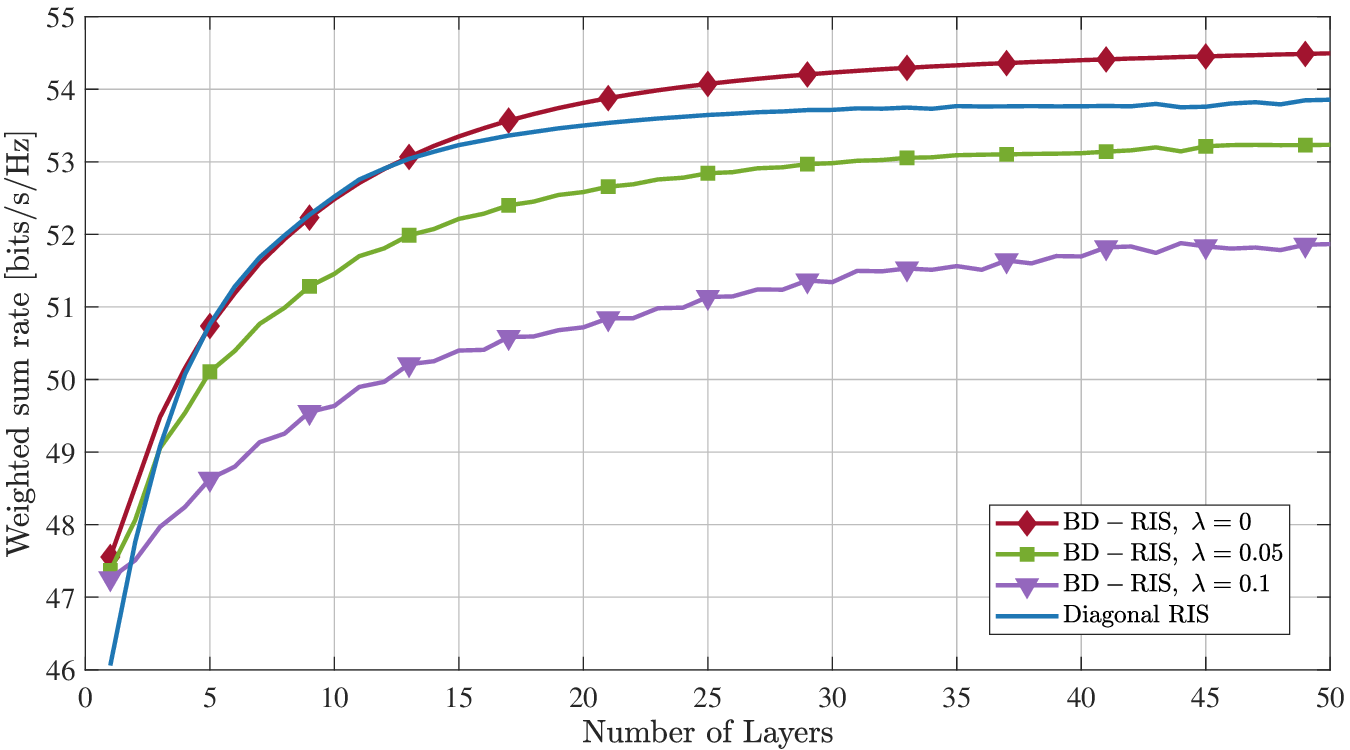}
    \caption{Convergence of URGANet for the BD-RIS with different sparsity weights $\lambda$ and for the diagonal RIS, with circuit power consumption ($L_n^2=25$, $P_n=30$~dBm).} 
    \label{fig:result2}
\end{figure}

Fig.~\ref{fig:result2} repeats the convergence study with the circuit power of the inter-element connections drawn from the shared power budget, for $\lambda\in\{0,0.05,0.1\}$. Without sparsity control ($\lambda=0$), the BD-RIS still outperforms the diagonal RIS, but its gain shrinks from about $2.8$~bits/s/Hz in Fig.~\ref{fig:result1} to about $0.6$~bits/s/Hz. This loss can be explained by the power model. The fully connected surface with $L_n^2=25$ elements has $300$ connections, which together with the element circuits consume $325$~mW of the $1$~W budget. At high SINR, this costs about $0.5$~bits/s/Hz per user, about $2$~bits/s/Hz over the four users, which matches the observed loss. Hence, most of the rate gain provided by the additional degrees of freedom of the BD-RIS is offset by the loss of transmit power to its own circuitry. Increasing $\lambda$ lowers the WSR further, to about $53$ and $52$~bits/s/Hz for $\lambda=0.05$ and $0.1$, respectively, both below the diagonal RIS. Since the solver maximizes the penalized objective $F$, a larger $\lambda$ drives the off-diagonal entries of $\bm{\Theta}_n$ towards zero at the expense of rate. In Fig.~\ref{fig:result2}, the circuit power is still allocated for the full set of connections. The figure thus shows only the cost of this sparsification. Its benefit, the circuit power freed once the weak connections are removed and the power is reallocated, is examined in Section~\ref{subsubsec:size}.

\begin{table}[t]
\centering
\caption{Number of Updates per Surface and Total Complex Multiplications
($L_n^2=25$, $J_{\max}=20$, $N_{\mathrm{ls}}=20$)}
\label{tab:cost}
\renewcommand{\arraystretch}{1.2}
\setlength{\tabcolsep}{3pt}
\footnotesize
\begin{tabular}{|l|c|c|c|c|}
\hline
\textbf{Solver} & $n_{\bm{\Theta}}$ & \textbf{Grad.} &
\textbf{Retr.} & \textbf{Mult.} \\
\hline
RCG ($I_{\max}=50$)  & $1000$ & $1050$ & $\le 20{,}000$ & $\le 2.93\times10^{9}$ \\
URGANet ($N_{\mathrm{layers}} = 50$)     & $50$   & $50$   & $50$           & $4.21\times10^{7}$ \\
URGANet ($N_{\mathrm{layers}} = 10$)      & $10$    & $10$    & $10$            & $8.42\times10^{6}$ \\
\hline
\end{tabular}
\end{table}

\begin{figure}[t!]
    \centering
    \includegraphics[scale=0.44]{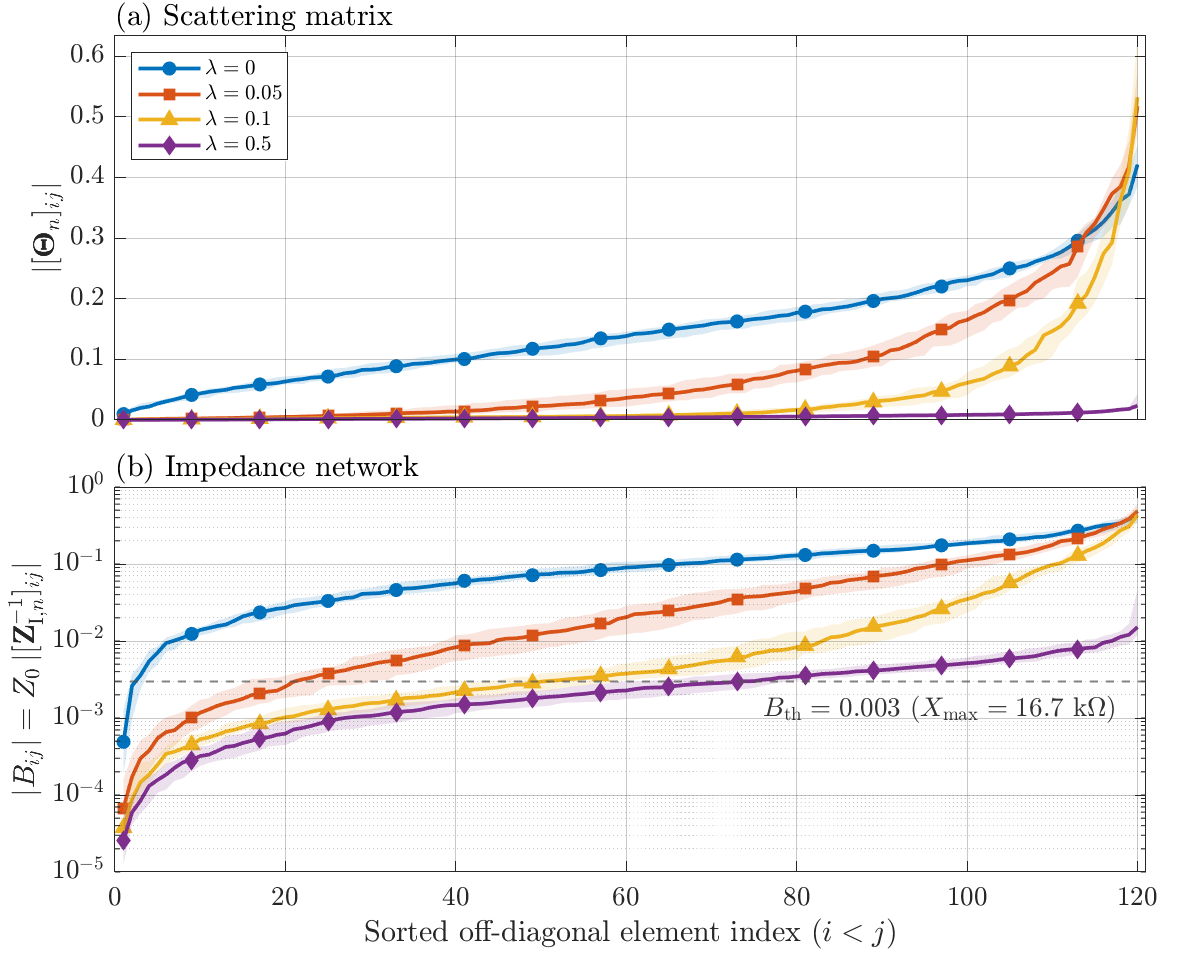}
    \caption{Sorted magnitudes of the 120 off-diagonal entries of (a) the scattering matrix $\bm{\Theta}_n$ and (b) the impedance network, $|[\mathbf{B}_n]_{ij}| = Z_0\big|[\mathbf{Z}_{\mathrm{I},n}^{-1}]_{ij}\big|$, for different sparsity weights $\lambda$ (URGANet, $L_n^2 = 16$, $P_n = 30$~dBm). The lines show the median and the shaded areas the 25--75\% range over the test channels.}
    \label{fig:result3}
\end{figure}

\begin{figure}[t!]
    \centering
    \includegraphics[scale=0.47]{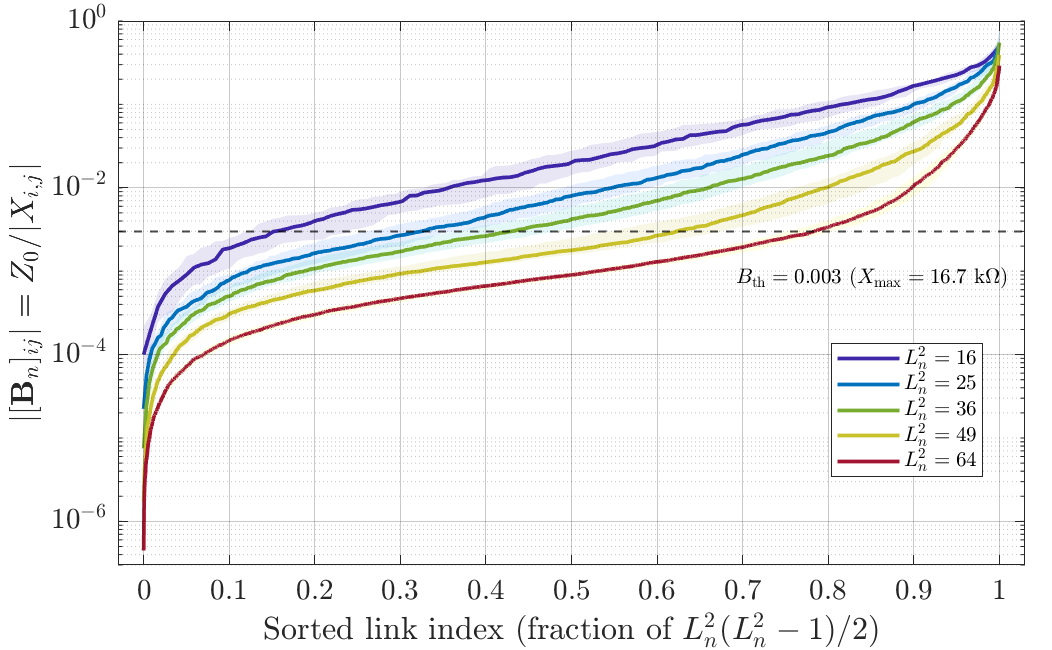}
    \caption{Sorted magnitudes of the off-diagonal entries of the impedance network, $|[\mathbf{B}_n]_{ij}| = Z_0/|X_{i,j}|$, versus the normalized link index for different surface sizes (URGANet, $P_n = 35$~dBm, $\lambda = 0.05$). The lines show the median and the shaded areas show the 25--75\% range over the test channels}
    \label{fig:sorted_B_size}
\end{figure}

Fig.~\ref{fig:result3} shows, for $L_n^2 = 16$ and different $\lambda$, the magnitudes of the 120 distinct off-diagonal entries of $\bm{\Theta}_n$ in
Fig.~\ref{fig:result3}(a) and of the corresponding entries of the impedance network, $|B_{ij}| = Z_0\big|[\mathbf{Z}_{\mathrm{I},n}^{-1}]_{ij}\big|$, in
Fig.~\ref{fig:result3}(b), both sorted in ascending order. Without the sparsity penalty ($\lambda = 0$), the entries of $\bm{\Theta}_n$ increase smoothly. As $\lambda$ increases, most entries of $\bm{\Theta}_n$ are driven towards zero, while the largest ones grow to above $0.5$. This growth is a consequence of
losslessness, since every row of the unitary $\bm{\Theta}_n$ has unit norm. For $\lambda = 0.5$, almost all off-diagonal entries vanish and
$\bm{\Theta}_n$ approaches a diagonal matrix, recovering the single-connected architecture. Fig.~\ref{fig:result3}(b) shows that this sparsification carries over to the network in practice. The sorted $|B_{ij}|$ shift downwards by one to two orders of magnitude, and the number of connections
with $|B_{ij}| \ge B_{\mathrm{th}}$ decreases with increasing $\lambda$. The magnitudes remain continuously distributed, and the number of removed connections is therefore determined by the pruning threshold $\lambda$ and $B_{\mathrm{th}}$. We use $\lambda = 0.05$ and $B_{\mathrm{th}} = 0.003$ in the following.

\subsection{Effect of the Surface Size}
\label{subsubsec:size}

\begin{figure}[t!]
    \centering
    \includegraphics[scale=0.55]{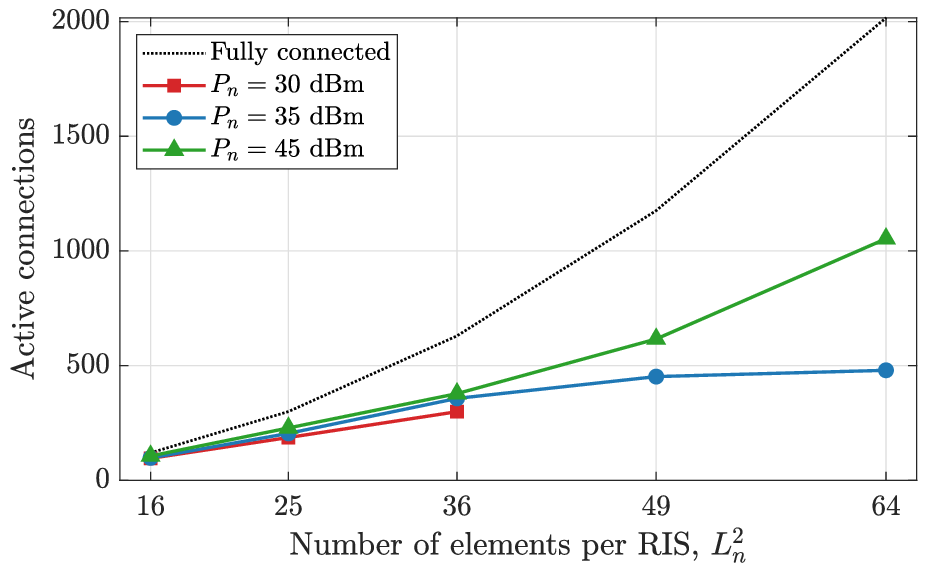}
    \caption{Active connections per RIS after network pruning ($B_{\mathrm{th}} = 0.003$) versus the number of elements for URGANet at different transmit power budgets, compared with the fully connected surface ($\lambda = 0.05$).}
    \label{fig:active_vs_N}
\end{figure}
To examine how the pruning scales with the surface size,
Fig.~\ref{fig:sorted_B_size} shows the sorted magnitudes of the network entries for different $L_n^2$ at $P_n = 35$~dBm and $\lambda = 0.05$. For all surface sizes, the strongest connections have similar magnitudes, close to $|B_{ij}| \approx 0.3$--$0.5$, whereas the bulk of the distribution shifts downwards as $L_n^2$ grows. The fraction of connections above $B_{\mathrm{th}}$ therefore decreases with the surface size. Hence, a larger surface adds mainly weak connections, which carry little current and are removed by the pruning, while the number of strong connections grows slowly.

To quantify how many connections the sparsity penalty saves, Fig.~\ref{fig:active_vs_N} reports the number of active connections per RIS after pruning for $\lambda=0.05$. The surviving fraction decreases with the surface size. At $P_n = 35$~dBm, URGANet keeps about 80\% of the 120 connections for $L_n^2 = 16$, but only about 25\% of the 2016 connections for $L_n^2 = 64$. The number of active connections saturates at about 470--490 for $L_n^2 \ge 49$, far below the quadratic count of the fully connected surface. At 45~dBm, the fraction settles at about one half for $L_n^2 \ge 49$. For every surface size, the number of active connections increases with the transmit power. Since the transmit power is allocated for the full set of connections during the optimization, this dependence on $P_n$ does not arise from the circuit power itself, but from the balance between the rate and the penalty $\lambda\Omega$ in $F$. At high power, the inter-element connections contribute more to the rate, and fewer of them are worth sacrificing. 

\begin{figure}[t!]
    \centering
    \includegraphics[scale=0.45]{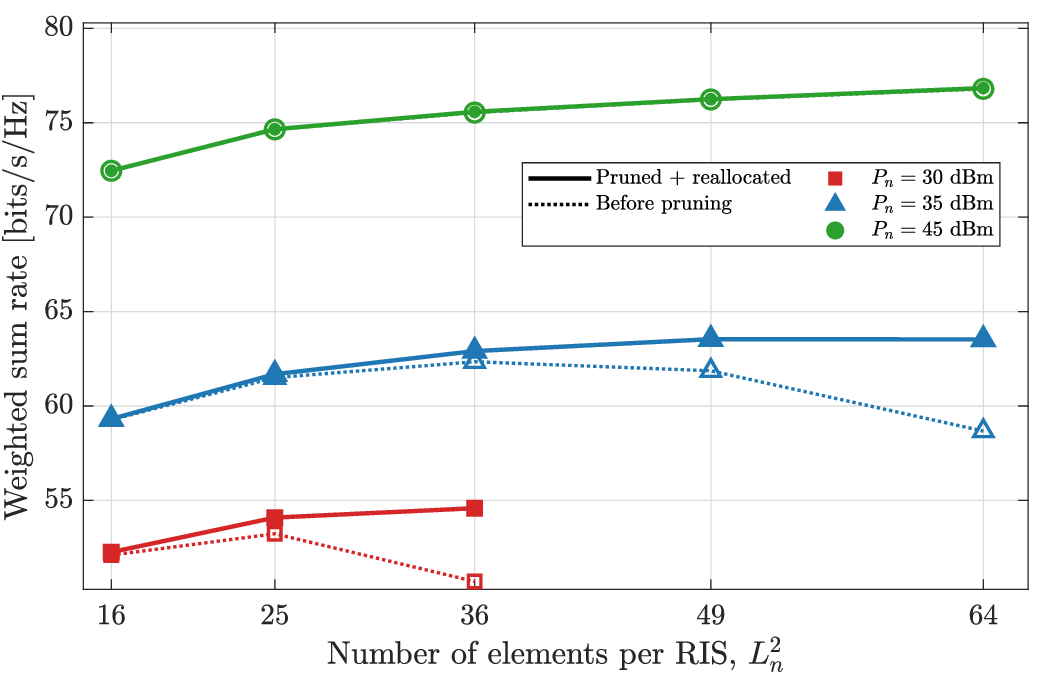}
    \caption{WSR of URGANet before and after network pruning and power reallocation versus the number of elements at different shared power budgets ($\lambda = 0.05$).}
    \label{fig:wsr_vs_N}
\end{figure}

The effect of pruning on the rate is shown in Fig.~\ref{fig:wsr_vs_N}. Before pruning, the WSR of URGANet peaks at an intermediate surface size, at $L_n^2=25$ for $30$~dBm and at $L_n^2=36$ for $35$~dBm, and then decreases, since the circuit power of the fully connected network grows quadratically with $L_n^2$. After pruning and power reallocation, this decrease largely disappears, and the WSR saturates instead. The recovered rate grows with the surface size and is largest at low power, reaching about $4$~bits/s/Hz for $L_n^2=36$ at $30$~dBm and $5$~bits/s/Hz for $L_n^2=64$ at $35$~dBm, whereas at $45$~dBm the curves before and after pruning coincide, as the circuit power is a negligible part of the budget. The size of the gain agrees with the power model. For $L_n^2=64$ at $35$~dBm, pruning to about $490$ connections raises the power of each user from about $0.54$ to $1.30$~W, i.e., by $3.8$~dB, which at high SINR corresponds to about $1.3$~bits/s/Hz per user, or $5.1$~bits/s/Hz over the four users.

\begin{figure}[t!]
    \centering
    \includegraphics[scale=0.385]{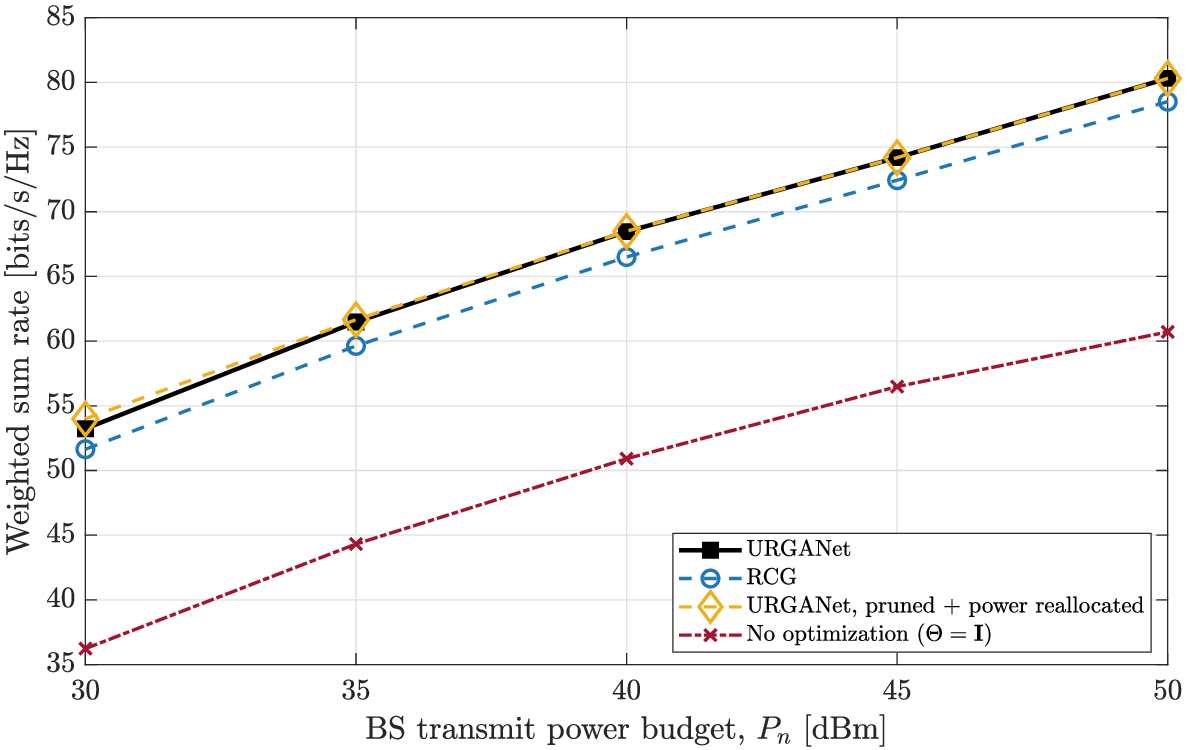}
    \caption{WSR versus BS transmit power budget for URGANet before and after pruning with power reallocation, RCG, and the unoptimized surface ($L_n^2=25$, $\lambda=0.05$).}
    \label{fig:wsr_vs_P}
\end{figure}

\subsection{Effect of the Power Budget}
\label{subsubsec:power}

As can be seen from Fig.~\ref{fig:wsr_vs_P}, the WSR of all schemes increases with the power budget almost linearly. URGANet outperforms RCG over the whole range, by about $1.6\,\mathrm{bits/s/Hz}$ ($3\%$) at $30\,\mathrm{dBm}$ and $1.8\,\mathrm{bits/s/Hz}$ ($2\%$) at $50\,\mathrm{dBm}$, and both solvers clearly outperform the unoptimized surface, by up to about $20\,\mathrm{bits/s/Hz}$ for URGANet. Pruning and reallocating the freed power adds about $0.9\,\mathrm{bits/s/Hz}$ at $30\,\mathrm{dBm}$, in agreement with Fig.~\ref{fig:wsr_vs_N}, and about $0.2\,\mathrm{bits/s/Hz}$ at $35\,\mathrm{dBm}$, and has a negligible effect from $40\,\mathrm{dBm}$ onwards. For $L_n^2 = 25$, the circuit power of the connections is thus a significant part of the budget only at low transmit power.

\section{Conclusion}
\label{sec:conclusion}

This paper studied the WSR maximization of a two-cluster BD-RIS-assisted system under EMI and inter-RIS reflections, with the circuit power of the inter-element connections drawn from the same budget as the transmit power. The scattering matrices were designed accounting for individual and joint effects of EMI and IRR, while reciprocity and sparsity were promoted through penalties and losslessness was kept exactly on the unitary manifold. For this non-convex problem, we developed an alternating RCG solver based on FP, and unfolded it into a network of $N_{\mathrm{layers}}$ layers whose only trainable parameters are the step sizes of the Riemannian updates. Unfolding replaces many RCG iterations with a few learned layers, greatly reducing the online computational cost, and pruning weak connections afterwards frees power for transmission.

The numerical results show that, without connection cost, the BD-RIS outperforms the diagonal RIS. With only a few layers, URGANet converges faster and to a higher WSR than RCG, at a much lower computational complexity. When the connection power is accounted for, the WSR of the fully connected surface peaks at an intermediate number of elements at low and moderate power, since its circuit power grows quadratically with the surface size. Pruning the weak connections and reallocating the freed power recovers most of this loss. This benefit is largest for large surfaces at low transmit power.


\appendices
\section{Proof of Proposition~\ref{thm:gradient}}
\label{app:gradient}

The terms $\log_2(1+\tau_{kn}) - \tau_{kn}/\ln 2$ of \eqref{eq:qt} do not depend on the scattering matrices, so each user contributes only the bracket of \eqref{eq:qt}, weighted by $\xi_{kn}$ in \eqref{eq:xi}. We first treat the users of cluster $n$ and then those of cluster $m$.

\emph{Desired signal.}
Following the steps in the proof of \cite[Lemma~2]{fidanovski2026reciprocal},
\begin{align}
\nabla_{\bm{\Theta}_n}\,2\sqrt{p_{kn}}\Re\big\{\zeta_{kn}^{*}\mathbf{e}_{kn}^{\mathsf H}\mathbf{u}_{kn}\big\}
&= 2\sqrt{p_{kn}}\left(\zeta_{kn}^{*}\,\frac{\partial\big(\mathbf{e}_{kn}^{\mathsf H}\mathbf{u}_{kn}\big)}{\partial\bm{\Theta}_n}\right)^{*} \nonumber\\
&= 2\sqrt{p_{kn}}\;\zeta_{kn}\,\mathbf{g}_{kn}\,
\mathbf{u}_{kn}^{\mathsf H}\mathbf{H}_n^{\mathsf H}.
\label{eq:grad_sig}
\end{align}

\emph{Signal-plus-interference power.} The second term in \eqref{eq:qt} is
$-|\zeta_{kn}|^2 D_{kn}$, with $D_{kn}$ given by \eqref{eq:D}. According
to \cite[Lemma~2]{fidanovski2026reciprocal}, the first two sums in \eqref{eq:D} give
\begin{align}
\nabla_{\bm{\Theta}_n} &\sum_{i=1}^{K_n} p_{in}\,
  |\mathbf{e}_{kn}^{\mathsf H}\mathbf{u}_{in}|^2 \nonumber\\
&= 2\sum_{i=1}^{K_n} p_{in}\,
  \big(\mathbf{e}_{kn}^{\mathsf H}\mathbf{u}_{in}\big)\,
  \mathbf{g}_{kn}\mathbf{u}_{in}^{\mathsf H}\mathbf{H}_n^{\mathsf H}.
\label{eq:grad_intra}
\end{align}
\begin{align}
\nabla_{\bm{\Theta}_n} &\sum_{j=1}^{K_m} p_{jm}\,
  \big|\mathbf{g}_{kn}^{\mathsf H}\bm{\Theta}_n\tilde{\mathbf{c}}_{jm}\big|^2 \nonumber\\
&= 2\sum_{j=1}^{K_m} p_{jm}\,
  \big(\mathbf{g}_{kn}^{\mathsf H}\bm{\Theta}_n\tilde{\mathbf{c}}_{jm}\big)\,
  \mathbf{g}_{kn}\tilde{\mathbf{c}}_{jm}^{\mathsf H}.
\label{eq:grad_irr}
\end{align}
The first EMI term is a quadratic form in $\bm{\Theta}_n$. By the cyclic property of the trace, it equals $A_n\sigma_n^2\,\mathrm{tr}\big(\bm{\Theta}_n
\mathbf{R}_n\bm{\Theta}_n^{\mathsf H}\mathbf{g}_{kn}\mathbf{g}_{kn}^{\mathsf H}\big)$.
For Hermitian matrices $\mathbf{M}$ and $\mathbf{R}$, the gradient
$\nabla_{\bm{\Theta}_n}\mathrm{tr}\big(\bm{\Theta}_n\mathbf{R}\,\bm{\Theta}_n^{\mathsf H}
\mathbf{M}\big) = 2\,\mathbf{M}\,\bm{\Theta}_n\mathbf{R}$ follows from
\cite[Table~4.3]{hjorungnes2011complex}, and choosing
$\mathbf{M} = \mathbf{g}_{kn}\mathbf{g}_{kn}^{\mathsf H}$ then gives
\begin{align}
\nabla_{\bm{\Theta}_n} &\Big( A_n\sigma_n^2\,
  \mathbf{g}_{kn}^{\mathsf H}\bm{\Theta}_n\mathbf{R}_n
  \bm{\Theta}_n^{\mathsf H}\mathbf{g}_{kn} \Big) \nonumber\\
&= A_n\sigma_n^2\,\nabla_{\bm{\Theta}_n}
  \mathrm{tr}\big(\bm{\Theta}_n\mathbf{R}_n\bm{\Theta}_n^{\mathsf H}
  \mathbf{g}_{kn}\mathbf{g}_{kn}^{\mathsf H}\big) \nonumber\\
&= 2A_n\sigma_n^2\,\mathbf{g}_{kn}\mathbf{g}_{kn}^{\mathsf H}
  \bm{\Theta}_n\mathbf{R}_n.
\label{eq:grad_emi}
\end{align}
The second EMI term is obtained in the same way, with $A_n\sigma_n^2\mathbf{R}_n$ replaced by $\tilde{\mathbf{R}}_{mn}$, which yields
\begin{equation}
\nabla_{\bm{\Theta}_n}
  \mathbf{g}_{kn}^{\mathsf H}\bm{\Theta}_n\tilde{\mathbf{R}}_{mn}
  \bm{\Theta}_n^{\mathsf H}\mathbf{g}_{kn}
= 2\,\mathbf{g}_{kn}\mathbf{g}_{kn}^{\mathsf H}
  \bm{\Theta}_n\tilde{\mathbf{R}}_{mn}.
\label{eq:grad_irremi}
\end{equation}

The gradient of $-|\zeta_{kn}|^2 D_{kn}$ is therefore $-|\zeta_{kn}|^2$ times the sum of \eqref{eq:grad_intra}, \eqref{eq:grad_irr}, \eqref{eq:grad_emi}
and \eqref{eq:grad_irremi}.

\emph{Cross-cluster contributions.} The derivation so far covers only the users of cluster $n$. To see what remains, we split the objective
\eqref{eq:surrogate} into the users of the cluster being updated and those of the other cluster,
\begin{equation}
\hat{F} = \sum_{k=1}^{K_n} w_{kn}\hat{\eta}_{kn}
        + \sum_{j=1}^{K_m} w_{jm}\hat{\eta}_{jm}
        - \nu\Psi(\bm{\Theta}_n)
        - \lambda\Omega(\bm{\Theta}_n) + C_m,
\label{eq:F_split}
\end{equation}
where $C_m = -\nu\Psi(\bm{\Theta}_m) - \lambda\Omega(\bm{\Theta}_m)$ does not
depend on $\bm{\Theta}_n$, so that
\begin{equation}
\begin{split}
\nabla_{\bm{\Theta}_n}\hat{F}
&= \sum_{k=1}^{K_n} w_{kn}\nabla_{\bm{\Theta}_n}\hat{\eta}_{kn}
+ \sum_{j=1}^{K_m} w_{jm}\nabla_{\bm{\Theta}_n}\hat{\eta}_{jm}\\
&\quad - \nu\nabla_{\bm{\Theta}_n}\Psi(\bm{\Theta}_n)
- \lambda\nabla_{\bm{\Theta}_n}\Omega(\bm{\Theta}_n).
\end{split}
\label{eq:grad_split}
\end{equation}
The first sum was derived above. The second sum would vanish if the two clusters were decoupled, but $\bm{\Theta}_n$ lies on the inter-RIS path through which the signals and EMI of cluster $n$ reach the users of cluster $m$. To make this explicit, \eqref{eq:D} is written for user $j$ of cluster $m$ by
exchanging the cluster indices,
\begin{equation}
\begin{split}
D_{jm} &= \sum_{i=1}^{K_m} p_{im}
  \big|\mathbf{e}_{jm}^{\mathsf H}\mathbf{u}_{im}\big|^2
+ \sum_{i=1}^{K_n} p_{in}\,|d_{jm,in}|^2\\
&\quad+ A_m\sigma_m^2\,\mathbf{g}_{jm}^{\mathsf H}\bm{\Theta}_m
  \mathbf{R}_m\bm{\Theta}_m^{\mathsf H}\mathbf{g}_{jm} \\
&\quad + A_n\sigma_n^2\,\mathrm{tr}\big(\bm{\Theta}_n\mathbf{R}_n
  \bm{\Theta}_n^{\mathsf H}\tilde{\mathbf{M}}_{jm}\big)
+ \sigma_w^2 ,
\end{split}
\label{eq:D_cross}
\end{equation}
where the IRR-borne EMI term
$\mathbf{g}_{jm}^{\mathsf H}\bm{\Theta}_m\tilde{\mathbf{R}}_{nm}\bm{\Theta}_m^{\mathsf H}\mathbf{g}_{jm}$,
with $\tilde{\mathbf{R}}_{nm}$ obtained from $\tilde{\mathbf{R}}_{mn}$ by exchanging the cluster indices, has been rewritten as a trace in $\bm{\Theta}_n$ using the cyclic property.
In \eqref{eq:D_cross},
$d_{jm,in} = \mathbf{g}_{jm}^{\mathsf H}\bm{\Theta}_m\mathbf{G}_{nm}^{\mathsf H}
\bm{\Theta}_n\mathbf{H}_n\mathbf{u}_{in}
= \mathbf{a}_{jm}^{\mathsf T}\bm{\Theta}_n\big(\mathbf{H}_n\mathbf{u}_{in}\big)$
is linear in $\bm{\Theta}_n$, with $\mathbf{a}_{jm}$ and
$\tilde{\mathbf{M}}_{jm}$ as defined in Section~\ref{subsec:gradient}.
Of the five terms in \eqref{eq:D_cross}, only the second, the IRR-borne leakage of the $K_n$ streams of cluster $n$, and the fourth, the EMI of RIS $n$ relayed through RIS $m$, depend on $\bm{\Theta}_n$. Applying \cite[Lemma~2]{fidanovski2026reciprocal} to the second term and \cite[Table~4.3]{hjorungnes2011complex} to the fourth gives
\begin{equation}
\nabla_{\bm{\Theta}_n}\sum_{i=1}^{K_n} p_{in}\,|d_{jm,in}|^2
= 2\sum_{i=1}^{K_n} p_{in}\,d_{jm,in}\,
  \mathbf{a}_{jm}^{*}\big(\mathbf{H}_n\mathbf{u}_{in}\big)^{\mathsf H},
\label{eq:grad_cross_sig}
\end{equation}
\begin{equation}
\nabla_{\bm{\Theta}_n}\, A_n\sigma_n^2\,
  \mathrm{tr}\big(\bm{\Theta}_n\mathbf{R}_n\bm{\Theta}_n^{\mathsf H}
  \tilde{\mathbf{M}}_{jm}\big)
= 2A_n\sigma_n^2\,\tilde{\mathbf{M}}_{jm}\bm{\Theta}_n\mathbf{R}_n.
\label{eq:grad_cross_emi}
\end{equation}

\emph{Penalty terms.} Following \cite[eq.~(31)]{fidanovski2026reciprocal}, the reciprocity penalty \eqref{eq:psi} gives
\begin{equation}
\nabla_{\bm{\Theta}_n}\,\nu\,\Psi(\bm{\Theta}_n)
= 4\nu\big(\bm{\Theta}_n - \bm{\Theta}_n^{\mathsf T}\big).
\label{eq:grad_psi}
\end{equation}

For the sparsity penalty \eqref{eq:sparsity}, each off-diagonal entry contributes $|[\bm{\Theta}_n]_{ij}|$, whose complex gradient \eqref{eq:cgrad} is $[\bm{\Theta}_n]_{ij}/|[\bm{\Theta}_n]_{ij}| = e^{j\angle[\bm{\Theta}_n]_{ij}}$ wherever $[\bm{\Theta}_n]_{ij} \neq 0$. At zero entries, $|\cdot|$ is not differentiable, and \eqref{eq:grad_omega} then gives the value $0$, which is a valid subgradient. Hence $\lambda\bm{\Gamma}_n$ in \eqref{eq:grad_omega} is a subgradient of $\lambda\Omega(\bm{\Theta}_n)$, and it equals the gradient up to the constant $\epsilon$ away from zero. Consistently with Section~\ref{subsec:penalized}, it acts on both entries of every off-diagonal pair.

\emph{Complete gradient.} Substituting \eqref{eq:grad_sig} to
\eqref{eq:grad_irremi} into the first sum of \eqref{eq:grad_split},
\eqref{eq:grad_cross_sig} and \eqref{eq:grad_cross_emi} into the second, each rate term weighted by \eqref{eq:xi}, and \eqref{eq:grad_psi} and \eqref{eq:grad_omega} into the penalty terms gives \eqref{eq:egrad}, which
completes the proof. 
\hfill $\blacksquare$

\bibliographystyle{IEEEtran}
\bibliography{refs}

\vfill\pagebreak

\end{document}